\documentclass[reqno,11pt]{amsart}
\usepackage{fullpage}
\usepackage{graphics,amsmath,amssymb,amsthm,accents,epic}
\usepackage{graphicx}
\usepackage{mathrsfs}
\usepackage{cite}
\usepackage[top=1 in,bottom=1 in,left=1.0 in,right=1.0 in]{geometry}
\usepackage{bm}
\usepackage{subfigure}
\usepackage{latexsym}
\usepackage{xcolor}
\usepackage[colorlinks,linkcolor=black,anchorcolor=blue,citecolor=blue]{hyperref}
\usepackage{amsfonts}
\usepackage{mathtools}
\usepackage{physics}
\usepackage{multirow}
\usepackage{caption}
\usepackage{ulem}

\allowdisplaybreaks
\numberwithin{equation}{section}

\def \tyb#1{\hbox{\tiny{[{\it{#1}}]}}}
\def \ty#1{\hbox{\tiny{{\it{#1}}}}}

\newcommand{\tc}{\,^t \hskip -2pt {\boldsymbol{c}}}

\newtheorem{prop}{Proposition}[section]
\newtheorem{theorem}{Theorem}[section]

\newcommand{\wh}{\widehat}
\newcommand{\wt}{\widetilde}
\newcommand{\Ga}{\boldsymbol{\Gamma}}
\newcommand{\bPhi}{\boldsymbol{\Phi}}

\newcommand{\bA}{\boldsymbol{A}}
\newcommand{\bB}{\boldsymbol{B}}
\newcommand{\bC}{\boldsymbol{C}}
\newcommand{\bM}{\boldsymbol{M}}
\newcommand{\bL}{\boldsymbol{L}}
\newcommand{\bN}{\boldsymbol{N}}
\newcommand{\br}{\boldsymbol{r}}
\newcommand{\bK}{\boldsymbol{K}}
\newcommand{\bu}{\boldsymbol{u}}
\newcommand{\bI}{\boldsymbol{I}}
\newcommand{\bG}{\boldsymbol{G}}
\newcommand{\bH}{\boldsymbol{H}}
\newcommand{\bF}{\boldsymbol{F}}
\newcommand{\bX}{\boldsymbol{X}}

\newcommand{\st}{\hbox{\tiny\it{T}}}
\newcommand{\nn}{\nonumber}

\usepackage{graphicx,tikz}
\graphicspath{{figures/}{../figures/}}

\begin{document}

\title{Cauchy matrix approach for $\mathrm{H2}^{\mathrm{a}}$ and $\mathrm{H3}^{\mathrm{m}}_{\delta}$ equations in the torqued Adler--Bobenko--Suris list}

\author{Jing Wang,~~Song-lin Zhao$^{*}$\\
\\\lowercase{\scshape{School of Mathematical Sciences, Zhejiang University of Technology, Hangzhou 310023, P.R. China}}}
\email{Corresponding Author: songlinzhao@zjut.edu.cn}

\begin{abstract}

In this paper, we develop the Cauchy matrix approach for the H2$^\mathrm{a}$ and H3$^\mathrm{m}_{\delta}$ equations in the torqued 
Adler--Bobenko--Suris list. Their plane wave factors determine the lattice dispersion relations, which, together with a rank-one 
Sylvester equation, form the corresponding determining equation sets. The associated scalar functions $S(\xi,\eta)$ and $V(\xi)$ connect 
the matrix framework with the nonlinear lattice equations through a common shift identity. For H2$^\mathrm{a}$, the construction proceeds through a
semi-autonomous Nijhoff--Quispel--Capel equation and a point transformation. For H3$^\mathrm{m}_{\delta}$, the plane wave factor is derived from an auto-B\"acklund transformation 
for $\delta=0$, and a combination of $V(1)$ and $V(-1)$ with parity-dependent coefficients accommodates general $\delta$. Compared with the Adler--Bobenko--Suris construction, 
the Sylvester equation is retained, while the dispersion relations introduce alternating dependence on the lattice variable $m$. 
Solving the determining equation sets for diagonal, Jordan-block and mixed spectral matrices yields multisoliton, Jordan-block and soliton-Jordan-block mixed 
solutions. Determinant representations and explicit low-order examples are also presented. 
The constructed H3$^\mathrm{m}_{\delta}$ solutions are two-periodic in $m$, as are the H2$^\mathrm{a}$ solutions after subtraction of their background.

\end{abstract}


\maketitle

\section{Introduction}

Discrete integrable systems have been studied extensively over the past few decades (see \cite{HJN2016} and references therein). 
Multidimensional consistency provides an integrability criterion for lattice equations, in the sense that the equation can be consistently embedded into 
a higher-dimensional system. For quadrilateral lattice equations of the form
\begin{align}
\label{quad-la}
Q(u,\wt{u},\wh{u},\wh{\wt{u}};p,q)=0, 
\end{align}
such consistency takes the form of consistency around a cube (CAC) \cite{NW2001,BS2002} and underlies the construction of B\"acklund transformations (BTs) and 
Lax pairs \cite{BS2002,N2002}. In \eqref{quad-la}, the dependent variable $u:=u_{n,m}$ is a function defined on the discrete coordinates 
$(n,m)\in\mathbb{Z}^{2}$, and the continuous lattice parameters $p$ and $q$ are associated with the $n$- and $m$-directions, respectively. 
We use the shift notation $\wt{u}\coloneqq u_{n+1,m}$, $\wh{u}\coloneqq u_{n,m+1}$ and naturally $\wh{\wt{u}}\coloneqq u_{n+1,m+1}$ (see Figure 1). 

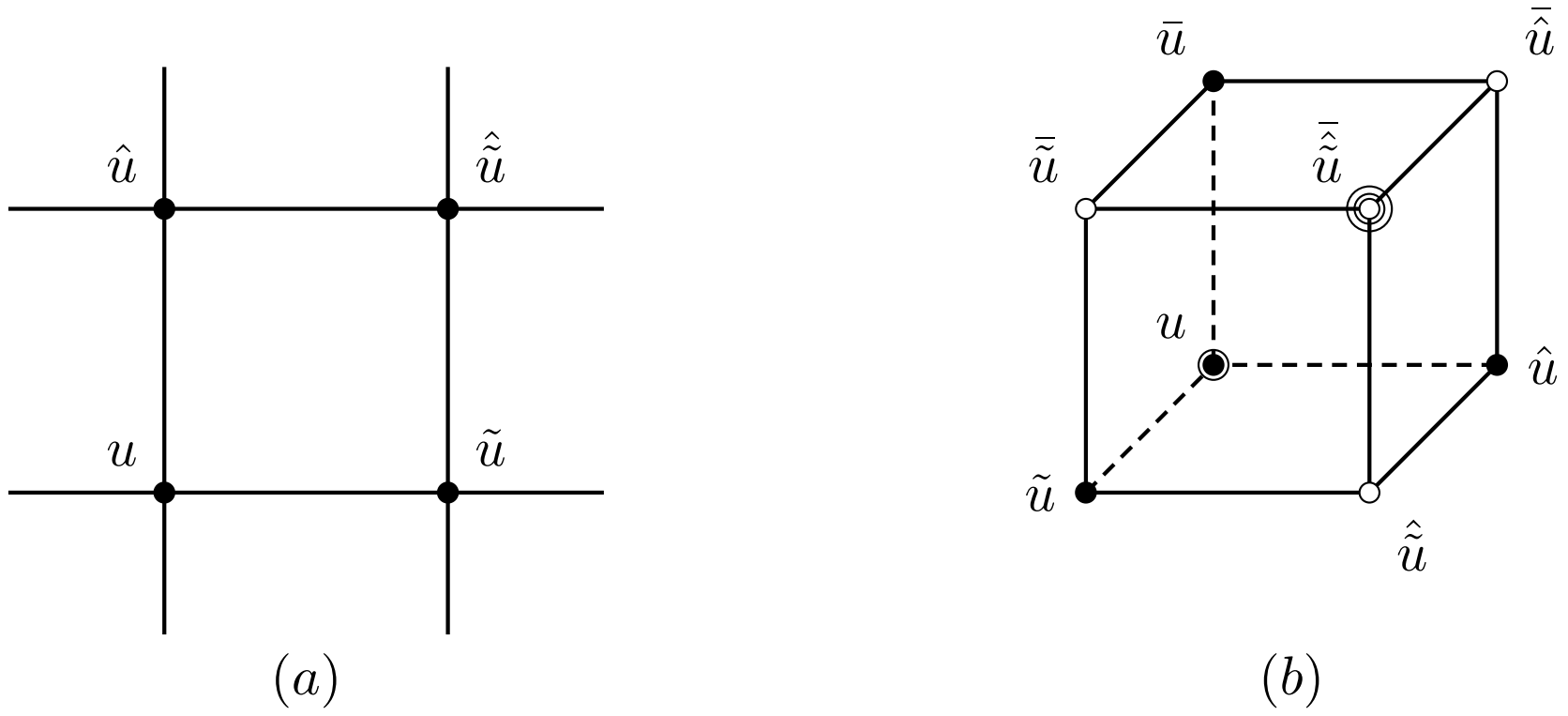
\begin{figure}[htbp]
    \centering
    \begin{tikzpicture}[scale=.5,font=\normalsize]
        \tikzset{
            nod/.style={
                circle, inner sep=0pt,
                fill=black, minimum size=4pt, draw
            },
            nod1/.style={
                circle, inner sep=0pt,
                fill=white, minimum size=4pt, draw
            },
            ring/.style={
                circle, inner sep=0pt,
                fill=none, draw, thin
            }
        }

        \begin{scope}
            \draw[thick] (-2.2,0) -- (6.2,0);
            \draw[thick] (-2.2,4) -- (6.2,4);
            \draw[thick] (0,-2) -- (0,6);
            \draw[thick] (4,-2) -- (4,6);

            \node[nod, label=above left:{$u$}]
                (a00) at (0,0) {};
            \node[nod, label=above right:{$\tilde{u}$}]
                (a10) at (4,0) {};
            \node[nod, label=above left:{$\hat{u}$}]
                (a01) at (0,4) {};
            \node[nod, label=above right:{$\hat{\tilde{u}}$}]
                (a11) at (4,4) {};

            \node at (2,-2.65) {$(a)$};
        \end{scope}

        \begin{scope}[xshift=13cm]
            \coordinate (u00) at (1.8,1.8);
            \coordinate (u10) at (0,0);
            \coordinate (u01) at (5.8,1.8);
            \coordinate (u11) at (4,0);

            \coordinate (v00) at (1.8,5.8);
            \coordinate (v10) at (0,4);
            \coordinate (v01) at (5.8,5.8);
            \coordinate (v11) at (4,4);

            \draw[thick,densely dashed]
                (u10) -- (u00) -- (u01);
            \draw[thick,densely dashed]
                (u00) -- (v00);

            \draw[thick]
                (u10) -- (u11) -- (u01) -- (v01)
                -- (v00) -- (v10) -- (u10);
            \draw[thick]
                (v10) -- (v11) -- (v01);
            \draw[thick]
                (u11) -- (v11);

            \node[nod, label=above left:{$u$}]
                at (u00) {};
            \node[nod, label=left:{$\tilde{u}$}]
                at (u10) {};
            \node[nod, label=right:{$\hat{u}$}]
                at (u01) {};
            \node[nod, label=above left:{$\bar{u}$}]
                at (v00) {};

            \node[nod1, label=below right:{$\hat{\tilde{u}}$}]
                at (u11) {};
            \node[nod1, label=above left:{$\bar{\tilde{u}}$}]
                at (v10) {};
            \node[nod1, label=above right:{$\bar{\hat{u}}$}]
                at (v01) {};
            \node[nod1, label=above left:{$\bar{\hat{\tilde{u}}}$}]
                at (v11) {};

            \node[ring,minimum size=6pt] at (u00) {};
            \node[ring,minimum size=6pt] at (v11) {};
            \node[ring,minimum size=9pt] at (v11) {};

            \node at (2.9,-2.65) {$(b)$};
        \end{scope}
    \end{tikzpicture}
    \caption{(a) The points on which the map is defined,
    and (b) the consistency cube.}
    \label{fig:map-consistency}
\end{figure}

In \cite{ABS2003}, Adler, Bobenko and Suris (ABS) used the property of CAC to classify quadrilateral lattice equations
that are affine linear, have $D_4$ symmetry and satisfy the tetrahedron property. 
They obtained a finite list, now referred to as the ABS list, which consists of nine equations: 
H1, H2, $\mathrm{H3}_\delta$, $\mathrm{A1}_\delta$, A2, $\mathrm{Q1}_\delta$, Q2,
$\mathrm{Q3}_\delta$ and Q4. Their explicit forms are collected in Appendix \ref{app:abs}.
Among the list, some are categorized as lattice Korteweg--de Vries (KdV) type equations. For instance, H1, the ``lowest'' member in the list, is
nothing but the well-known lattice potential KdV equation, which first appeared
as a nonlinear superposition of BTs of the potential KdV equation \cite{WE1973}. In addition,
H3$_{0}$ corresponds to the lattice potential modified KdV equation and Q1$_{0}$ is the lattice
Schwarzian KdV equation, i.e., the cross-ratio equation (see review paper \cite{NC1995}). It is worth noting
that all these three equations can be derived from the Nijhoff--Quispel--Capel (NQC) equation via distinct
parameter choices \cite{NQC1983}. 

Several methods have been developed for constructing exact solutions of the ABS equations. BTs have been used to construct the one-soliton solution of 
Q4 \cite{AHN2007} and the $N$-soliton solutions of $\mathrm{Q3}_{\delta}$ \cite{AHN2008}, while a constructive approach that combines the 
superposition principle for BTs with a method for solving the associated Riccati map was developed in \cite{AN2010}. 
In the bilinear setting, Casoratian-type $N$-soliton solutions of H1, H2, H3$_{\delta}$ and Q1$_{\delta}$ were obtained in \cite{HZ2009} 
and were subsequently extended to further classes of solutions of H1 \cite{ZZ2010}.
Inverse scattering transforms were established for H1 \cite{BJ2010} and for the members of the list other than Q4 \cite{B2012}. 
Darboux and binary Darboux transformations were developed for the H1 \cite{SNZ2014} and for the H3$_{0}$ \cite{SNZ2017}. 
Rational solutions of the ABS equations were also constructed in a series of papers \cite{SZ2011,ZZ2017,ZZ2019}.
The present paper follows the Cauchy matrix line of attack, whose main features are recalled below.

A subsequent classification in \cite{ABS2009} allows the six faces of the cube to carry different equations (see Figure 2) and treats the 
nondegenerate $Q$-type case without assuming square symmetry. This departs from the ABS construction of \cite{ABS2003}, in which $A$ and $B$ are copies of $Q$ 
with parameters  $(p,r)$ and $(q,r)$, respectively: once the face equations are allowed to differ, it becomes possible to pose different equations on adjacent faces of the cube. 
In this situation CAC may be formulated as an initial-value problem as follows: given the initial values $u,\wt{u},\wh{u},v$, 
the bottom, front and left faces determine $\wh{\wt{u}},\wt{v},\wh{v}$, respectively, and CAC requires the top, back and right faces to yield the same value of 
$\wh{\wt{v}}$. Based on this generalization, asymmetric cube systems with the tetrahedron property, 
including their degenerate cases, were classified in \cite{Bo201112}, and the Bianchi permutability of the BTs of these systems was established in \cite{Bo2013}.
Further developments in this direction include triplets of homogeneous quadratic quad-equations \cite{H2019} and multi-component systems built from cyclic 
permutations \cite{ZKZ2020}.
\begin{figure}[htbp]
    \centering
    \begin{tikzpicture}[scale=.5,font=\normalsize]
        \tikzstyle{nod1}= [circle, inner sep=0pt, fill=white, minimum size=4pt, draw]
        \tikzstyle{nod}= [circle, inner sep=0pt, fill=black, minimum size=4pt, draw]
        \node[nod] (u00) at (0,0) [label=below: $u$] {};
        \node[nod] (u10) at (4,0) [label=below: $\wt{u}$] {};
        \node[nod] (u01) at  (3,1.22) [label=below: $\wh{u}$] {};
        \node[nod1] (u11) at (4+3,1.22) [label=below: $\wh{\wt{u}}$] {};
        \node[nod] (v00) at (0,4) [label=left: $v$] {};
        \node[nod1] (v10) at (4,4) [label=below right: $\wt{v}$] {};
        \node[nod1] (v01) at (3,4+1.22) [label=left: $\wh{v}\ \ $] {};
        \node[nod1] (v11) at (4+3,4+1.22) [label=right: $\wh{\wt{v}}$] {};

        \draw (4/2,-.5) node {$p$};
        \draw (-.5,4/2) node {$r$};
        \draw (3/2-.5,1.22/2+.25) node {$q$};

        \draw[font=\Large]  (4/2,4/2) node {$A$};
        \draw[font=\Large]  (4+3/2,4/2+1.22/2) node {$B$};
        \draw[font=\Large]  (4/2+3/2,4+1.22/2) node {$Q$};

        \draw[thick]  (u00) -- (u10) -- (u11) -- (v11) -- (v10);
        \draw[thick]  (u00) -- (v00) -- (v01) -- (v11);
        \draw[thick]  (v00) -- (v10) -- (u10);
        \draw[thick,dashed]  (u00)  -- (u01) -- (u11);
        \draw[thick,dashed]  (u01) -- (v01);
    \end{tikzpicture}
    \caption{Consistency: quad equations can be posed on the six faces of a cube, we have $A=0$ on the front and back faces,
    $B=0$ on the left and right faces, and $Q=0$ on the top and bottom faces. The black dots indicate initial values. Each
    equation depends on two of the three lattice parameters $p$, $q$, $r$.}
    \label{fig:cac}
\end{figure}
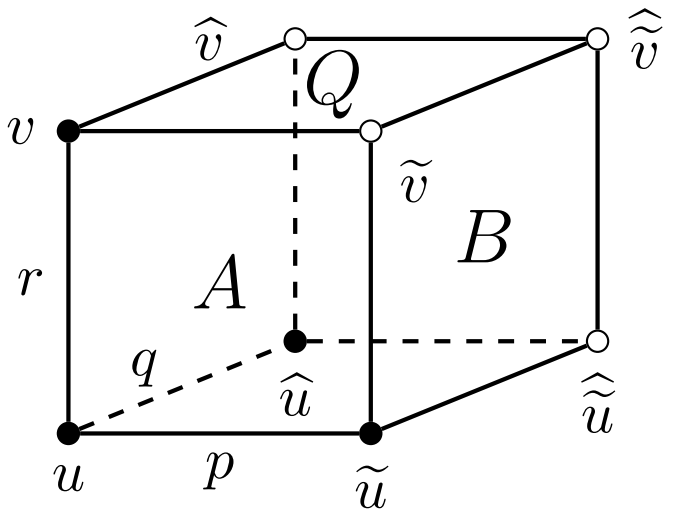

Inspired by the work of \cite{ZKZ2020}, Zhang et al. regarded the equations of the auto-BT as depending on two
2-component vectors and applied cyclic transformations to them. They proposed a torquing method that takes an auto-BT, 
invariant under the interchange $u\leftrightarrow v$, and produces another auto-BT for a different equation \cite{ZZK2021}. 
For an ABS equation $Q(u,\wt{u},\wh{u},\wh{\wt{u}};p,q)=0$, the additively and multiplicatively torqued forms are defined by
\begin{subequations}
\begin{align}
& Q^{\mathrm{a}}(u,\wt{u},\wh{u},\wh{\wt{u}};p,q)
=Q(u,\wh{\wt{u}},\wh{u},\wt{u};p+q,q),\\
& Q^{\mathrm{m}}(u,\wt{u},\wh{u},\wh{\wt{u}};p,q)
=Q(u,\wh{\wt{u}},\wh{u},\wt{u};pq,q).
\end{align}
\end{subequations}
In each case, the roles of $\wt{u}$ and $\wh{\wt{u}}$ are interchanged in $Q$. The superscript ``$\mathrm{a}$'' and ``$\mathrm{m}$'' 
refer to the additive and multiplicative changes of the lattice parameter, respectively. The resulting equations are listed in Appendix
\ref{app:torqued}. Among the torqued ABS list, the torqued H-type equations are special cases of trapezoidal $H^4$ equations \cite{Bo2012,Bo201112},
for which general solutions were obtained using Darboux integrability \cite{GSY2018}.
The torqued Q-type equations are related to their ABS counterparts by parameter changes. For the A-type equations,
additional changes of the dependent variable are needed, involving sign changes for $\mathrm{A1}^{\mathrm{a}}_{\delta}$
and inversion for $\mathrm{A2}^{\mathrm{m}}$ \cite{ZZK2021}. Known solutions can therefore be transferred wherever these
transformations are invertible, so we restrict attention to the H-type equations.

For $\mathrm{H1}^{\mathrm{a}}$, also referred to as the non-symmetric lattice KdV equation, BT, seed solution and a one-soliton solution were 
constructed in \cite{MZZ2024}. Multisoliton, Jordan-block and mixed solutions were subsequently obtained within the Cauchy matrix approach in \cite{WZS2024}. 
In the present paper we focus on the remaining two torqued H-type equations:
\begin{subequations}
\label{eq:h23}
\begin{align}
\label{eq:h2}
& \mathrm{H2}^{\mathrm{a}}:\quad (u-\wt{u})(\wh{\wt{u}}-\wh{u})
-p(u+\wt{u}+\wh{u}+\wh{\wt{u}}+p+2q)=0,\\
\label{eq:h3}
& \mathrm{H3}^{\mathrm{m}}_{\delta}:\quad {\mathring{p}}(u\wh{\wt{u}}+\wt{u}\wh{u})-u\wh{u}-\wt{u}\wh{\wt{u}}
+\delta{\mathring{q}}({\mathring{p}}^2-1)=0.
\end{align}
\end{subequations}
The parameters $p$ and $\mathring{p}$ are associated with the $n$-direction, and $q$ and $\mathring{q}$ with the $m$-direction. 
We take $p,{\mathring{p}},{\mathring{q}}$ and $\delta$ to be constants, with $p\ne0$ and ${\mathring{p}}\notin\{0,1,-1\}$. For $\mathrm{H2}^{\mathrm{a}}$, 
an auto-BT and a Lax pair have been constructed, and the auto-BT was used to derive a seed solution and the corresponding one-soliton 
solution carrying an explicit plane wave factor \cite{WKZ2021}. The H2$^{\mathrm{a}}$ is a semi-autonomous equation since the spacing 
parameter $q$ depends on $m$ (see Proposition 3.1 in \cite{WKZ2021}).

Cauchy matrix approach was first established by Nijhoff, Atkinson and Hietarinta in 2009 \cite{NAH2009} to solve the ABS list excluding Q4.
It is based on a Sylvester equation arising from the Cauchy kernel and two shift relations for dispersion relations.
Then scalar functions $S^{(i,j)}$ and $S(a,b)$ were introduced to generate some lattice KdV type equations and the NQC equation as the closed-forms. 
In \cite{FZZ2012,ZZ2013,XZZ2014,ZZS2012}, the Cauchy matrix scheme was developed to more general cases, which enable one to 
exploit the algebraic structure of Cauchy matrices and Sylvester-type matrix equations to establish connections between spectral parameters,
nonlinear evolution equations, and solutions beyond solitons. Since then, the Cauchy matrix approach has been widely adopted as an algebraic method 
in the study of integrable systems, such as elliptic ABS list \cite{NA2010}, Kadomtsev--Petviashvili type equations \cite{FZ2013}, 
Ablowitz--Kaup--Newell--Segur systems \cite{Z2016,Z2018,HSZ2025}, 
self-dual Yang--Mills equations \cite{LQYZ2022,LQZ2023}, discrete modified KdV-sine-Gordon equation \cite{CWZ2023},
semi-discrete Toda and sine-Gordon systems \cite{SLZZZ2025}, discrete Mikhailov model \cite{ZMZ2026}, discrete Gerdjikov--Ivanov models and their higher-order
counterparts \cite{MZ2027}, as well as integrable hierarchies \cite{HLZ2026,TLLLY2026}.

In this paper, we develop Cauchy matrix constructions for the torqued equations H2$^\mathrm{a}$ and H3$^\mathrm{m}_{\delta}$. 
Starting from their plane wave factors, we formulate determining equation sets (DESs) consisting of a rank-one Sylvester equation and 
the corresponding lattice dispersion relations. The associated scalar functions $S(\xi,\eta)$ and $V(\xi)$ connect these matrix 
relations with the nonlinear lattice equations through a common shift identity. 
For H2$^\mathrm{a}$, the shift relations satisfied by $S(\xi,\eta)$ yield a semi-autonomous NQC equation. Setting $(\xi,\eta)=(1,-1)$ 
in this equation and applying a point transformation, we obtain the H2$^\mathrm{a}$.
For H3$^\mathrm{m}_{\delta}$, we first use an auto-BT of H3$^\mathrm{m}_{0}$ to derive a seed solution, 
a one-soliton solution and its plane wave factor. The latter determines the dispersion relations of the Cauchy matrix scheme, in which the $m$-shift 
reverses the sign of the plane wave vector and induces two-periodicity in $m$. The resulting scalar identities show that $\alpha^n V(1)$ and 
$\alpha^{-n}V(-1)$ separately solve H3$^\mathrm{m}_{0}$. Combining these two expressions with parity-dependent coefficients gives
H3$^\mathrm{m}_{\delta}$. Diagonal, Jordan-block and mixed canonical forms of the 
spectral matrix then yield multisoliton, Jordan-block and soliton-Jordan-block mixed solutions for both equations. We further derive determinant 
representations of $S(1,-1)$ and $V(\pm1)$, present explicit low-order examples and examine their lattice dependence. In particular,
the constructed H3$^\mathrm{m}_{\delta}$ solutions are two-periodic in the $m$-direction, while the H2$^\mathrm{a}$ solutions have this property 
after subtraction of their background.

The paper is organized as follows. Section~2 introduces the Sylvester equation, the associated scalar functions and a basic shift 
identity used in both constructions. Section~3 develops the Cauchy matrix approach for H2$^\mathrm{a}$. Section~4 derives an auto-BT 
and a Lax pair for H3$^\mathrm{m}_{0}$, constructs a seed solution and a one-soliton solution to obtain the associated plane wave factor, 
and uses this factor to formulate the DES and establish the Cauchy matrix solution formula for H3$^\mathrm{m}_{\delta}$.
Section~5 solves the DESs for different canonical forms of the spectral matrix, presents determinant representations and illustrates several 
low-order solutions. Section~6 contains our conclusions. Appendices~A and~B collect the ABS equations and their torqued counterparts, respectively.

\section{Preliminaries}
\label{sec:master}

Both constructions in Sections 3 and 4 start from the Sylvester equation \cite{S1884}
\begin{align}
\label{eq:sylvester}
\bK\bM+\bM\bK=\br\tc,
\end{align}
where
\[\bM=(M_{i,j})_{N\times N},\quad \bK=(k_{i,j})_{N\times N},\quad
    \br=(\rho_1,\rho_2,\ldots,\rho_N)^{\st},\quad
    \tc=(c_1,c_2,\ldots,c_N).\]
The entries $M_{i,j}$ and $\rho_i$ depend on $(n,m)$, while $k_{i,j}$ and $c_i$ are constants. 
We use $^{\st}$ for matrix transpose and $\bI$ for the $N\times N$ identity matrix. The Sylvester equation \eqref{eq:sylvester} 
has a rank-one right-hand side, and for its solution, one needs the 
following proposition. 
\begin{prop}
\label{prop-1}
Let us denote the eigenvalue sets of $\bA$ and $\bB$ by $\mathcal{E}(\bA)$ and $\mathcal{E}(\bB)$, respectively.
For the known $\bA, \bB$ and $\bC$, the Sylvester equation 
\begin{align}
\label{SE}
\bA\bX-\bX\bB=\bC
\end{align}
has a unique solution $\bX$ if and only if $\mathcal{E}(\bA)\bigcap \mathcal{E}(\bB)=\varnothing$.
\end{prop}
 
In what follows, we assume $\mathcal{E}(\bK)\cap\mathcal{E}(-\bK)=\varnothing$ to guarantee the solvability of the Sylvester equation \eqref{eq:sylvester},
whose explicit solutions for $\bM$ have been presented in \cite{ZZ2013} with respect to canonical forms of $\bK$. In terms of this assumption, we know that 
matrix $\bK$ is invertible.  

We next define the scalar functions
\begin{subequations}
\label{eq:SV}
    \begin{align}
        \label{eq:S}
        & S(\xi,\eta)=\tc(\eta\bI+\bK)^{-1}(\bI+\bM)^{-1}(\xi\bI+\bK)^{-1}\br,\\
        \label{eq:V}
        & V(\xi)=1-\tc(\bI+\bM)^{-1}(\xi\bI+\bK)^{-1}\br,
    \end{align}
\end{subequations}
where $\xi$ and $\eta$ are auxiliary parameters independent of $n,m$. We assume 
$-\xi,-\eta\notin\mathcal{E}(\bK)$, and $\det(\bI+\bM)\ne0$, which ensure that the matrices $\xi\bI+\bK$,
$\eta\bI+\bK$ and $\bI+\bM$ are invertible.

In \cite{NAH2009}, functions $S(\xi,\eta)$ and $V(\xi)$ were introduced to construct the NQC equation. For a general matrix $\bK$ with constraints 
mentioned above, these two functions possess symmetry properties, as stated below (cf. \cite{ZZ2013}).
\begin{prop}
\label{prop-2}

For the functions $S(\xi,\eta)$ and $V(\xi)$ defined in \eqref{eq:SV}, whose entries are determined by the Sylvester equation 
\eqref{eq:sylvester}, one has the symmetry properties
\begin{subequations}
\label{eq:symm-SV}
    \begin{align}
        \label{eq:Symm-S}
        & S(\xi,\eta)=S(\eta,\xi),\\
        \label{eq:Symm-V}
        & V(\xi)=1-\tc(\xi\bI+\bK)^{-1}(\bI+\bM)^{-1}\br.
    \end{align}
\end{subequations}
\end{prop}

For a scalar parameter $x$ with $\pm x\notin\mathcal{E}(\bK)$, define an elementary shift operator $T_x$ by
\begin{subequations}
\label{eq:Tx-rM}
\begin{align}
\label{eq:Tx-r}
{T_x}\br=(x\bI-\bK)^{-1}(x\bI+\bK)\br.
\end{align}
Matrix $T_x\bM$ is the unique solution of \eqref{eq:sylvester} with $T_x\br$ in place of $\br$. Since
$(x\bI-\bK)^{-1}(x\bI+\bK)$ commutes with $\bK$, multiplying \eqref{eq:sylvester} by this matrix on the left gives
\begin{align}
\label{eq:Tx-M}
{T_x}\bM=(x\bI-\bK)^{-1}(x\bI+\bK)\bM.
\end{align}
\end{subequations}
The quantities $T_xS(\xi,\eta)$ and $T_xV(\xi)$ are defined by replacing $\bM,\br$ with $T_x\bM,T_x\br$ in \eqref{eq:S}
and \eqref{eq:V}. The dispersion relations in Sections \ref{sec:h2} and \ref{sec:h3} will specify which values of $x$
represent the required lattice shifts.

Multiplying \eqref{eq:Tx-M} by $x\bI-\bK$ on the left and then using \eqref{eq:sylvester} yields
\begin{align}
\label{eq:rankone}
(x\bI-\bK)({T_x}\bM)-\bM(x\bI-\bK)=\br\tc.
\end{align}

\begin{prop}
\label{prop:master}
Under \eqref{eq:sylvester} and \eqref{eq:Tx-rM}, and wherever $\bI+\bM$ and $\bI+T_x\bM$ are invertible, the
functions $S(\xi,\eta)$, $V(\xi)$ and $V(\eta)$ satisfy
\begin{align}
\label{eq:master}
1-(x+\eta){T_x} S(\xi,\eta)+(x-\xi)S(\xi,\eta)=({T_x} V(\xi))V(\eta).
\end{align}
\end{prop}
\begin{proof}
Introduce the auxiliary columns
\begin{subequations}
\label{uxi-u0}
\begin{align}
\label{uxi}
& \bu(\xi)=(\bI+\bM)^{-1}(\xi\bI+\bK)^{-1}\br, \\
\label{u0}
& \bu_0=(\bI+\bM)^{-1}\br,
\end{align}
\end{subequations}
under which 
\begin{align}
\label{re-SV-u}
S(\xi,\eta)=\tc(\eta\bI+\bK)^{-1}\bu(\xi),\quad V(\xi)=1-\tc\bu(\xi)=1-\tc(\xi\bI+\bK)^{-1}\bu_0.
\end{align}
Equation \eqref{uxi} implies 
\begin{align}
\label{uxi-equvi}
(\bI+\bM)\bu(\xi)=(\xi\bI+\bK)^{-1}\br.
\end{align}
Multiplying both sides of the $T_x$ version of \eqref{uxi-equvi} by the matrix $(x\bI-\bK)$, and using \eqref{eq:Tx-r} leads to
\begin{align}
\label{Txuxi-c1}
(x\bI-\bK)(\bI+{T_x}\bM)({T_x}\bu(\xi))=(\xi\bI+\bK)^{-1}(x\bI+\bK)\br=(x-\xi)(\xi\bI+\bK)^{-1}\br+\br.
\end{align}
Noting that the equation \eqref{eq:rankone} can be rewritten as 
\begin{align}
\label{TxM-c1}
(x\bI-\bK)(\bI+{T_x}\bM)=(\bI+\bM)(x\bI-\bK)+\br\,{{}^{t}\!\boldsymbol{c}}.
\end{align}
Substituting \eqref{TxM-c1} into \eqref{Txuxi-c1} and multiplying both sides from the left by $(\bI+\bM)^{-1}$ yield
\begin{align}
\label{eq:vectorshift}
(x\bI-\bK){T_x}\bu(\xi)=(x-\xi)\bu(\xi)+({T_x} V(\xi))\bu_0,
\end{align}
where we have used $1-\tc({T_x}\bu(\xi))={T_x} V(\xi)$. Furthermore,
left-multiplying \eqref{eq:vectorshift} by the matrix $\tc(\eta\bI+\bK)^{-1}$ and applying $(\eta\bI+\bK)^{-1}(x\bI-\bK)=(x+\eta)(\eta\bI+\bK)^{-1}-\bI$
together with the relation \eqref{re-SV-u}, we arrive at the shift relation \eqref{eq:master}.
\end{proof}

\section{Cauchy matrix approach for H2$^{\mathrm{a}}$}
\label{sec:h2}

The plane wave factor of H2$^{\mathrm{a}}$ derived in \cite{WKZ2021} admits the representation
\begin{align}
\label{eq:wave2closed}
\rho^{(1)}(k)=\rho_0^{(1)}\left(\frac{a+k}{a-k}\right)^n\left(\frac{{\epsilon_m}-k}{{\epsilon_m}+k}\right)^{(\epsilon_m-1)/2},
\end{align}
where $\epsilon_m=(-1)^m$ and $\rho_0^{(1)}$ is a constant.
When $m\geq1$, $\rho^{(1)}(k)$ is rewritten as 
\begin{align}
\label{eq:wave2}
\rho^{(1)}(k)=\rho_0^{(1)}\left(\frac{a+k}{a-k}\right)^n\prod^{m-1}_{j=0}\frac{\epsilon_j-k}{\epsilon_j+k}.
\end{align}
While when $m<1$, it reads 
\begin{align}
\rho^{(1)}(k)=\rho_0^{(1)}\left(\frac{a+k}{a-k}\right)^n\prod_{j=m-1}^{0}\frac{\epsilon_j-k}{\epsilon_j+k}. 
\end{align}

The shifts of $\rho^{(1)}(k)$, together with the Sylvester equation, give the DES-I
\begin{subequations}
    \label{eq:des2}
    \begin{align}
        \label{eq:des2Sylvester}
        & \bK\bM+\bM\bK=\br\tc,\\
        \label{eq:des2tilde}
        & (a\bI-\bK)\wt{\br}=(a\bI+\bK)\br,\\
        \label{eq:des2hat}
        & ({\epsilon_m}\bI+\bK)\wh{\br}=({\epsilon_m}\bI-\bK)\br.
    \end{align}
\end{subequations}
We assume $\pm a,\pm1\notin\mathcal{E}(\bK)$. Solving \eqref{eq:des2tilde} for $\wt{\br}$ yields \eqref{eq:Tx-r}
with $x=a$. Similarly, \eqref{eq:des2hat} produces \eqref{eq:Tx-r} with $x=-\epsilon_m$. Thus in this situation $T_a f=\wt{f}$ and
$T_{-\epsilon_m}f=\wh{f}$ for quantities formed from $\bM,\br$.

We first treat $\xi,\eta$ as free parameters and set $s=S(\xi,\eta)$. Substituting $x=a$ and $x=-\epsilon_m$ into \eqref{eq:master}, 
and using the symmetry relation \eqref{eq:Symm-S}, we obtain four relations
\begin{subequations}
    \label{eq:h2edges}
    \begin{align}
        \label{eq:h2edgea}
        & 1+(a-\xi)s-(a+\eta)\wt{s}=\wt{V}(\xi)V(\eta),\\
        \label{eq:h2edgeb}
        & 1+(a-\eta)s-(a+\xi)\wt{s}=\wt{V}(\eta)V(\xi),\\
        \label{eq:h2edgec}
        & 1-({\epsilon_m}+\xi)s+({\epsilon_m}-\eta)\wh{s}=\wh{V}(\xi)V(\eta),\\*
        \label{eq:h2edged}
        & 1-({\epsilon_m}+\eta)s+({\epsilon_m}-\xi)\wh{s}=\wh{V}(\eta)V(\xi).
    \end{align}
\end{subequations}
Taking \eqref{eq:h2edges} into the following identity 
\begin{align}
(\wt{V}(\xi)V(\eta))(\wh{\wt{V}}(\eta)\wh{V}(\xi))=(\wh{V}(\xi)V(\eta))(\wh{\wt{V}}(\eta)\wt{V}(\xi))
\end{align}
leads to
\begin{align}
\label{eq:h2product}
& \big(1+(a-\xi)s-(a+\eta)\wt{s}\big)\big(1+(a-\eta)\wh{s}-(a+\xi)\wh{\wt{s}}\big) \nn \\
& \quad =\big(1-({\epsilon_m}+\xi)s+({\epsilon_m}-\eta)\wh{s}\big)
\big(1-({\epsilon_m}+\eta)\wt{s}+({\epsilon_m}-\xi)\wh{\wt{s}}\big),
\end{align}
which is a semi-autonomous NQC equation. Expanding the equation \eqref{eq:h2product} and using $\epsilon_m^2=1$ we have
\begin{align}
\label{eq:h2generalclosure}
& (a^2+\xi\eta)(s-\wt{s})(\wh{s}-\wh{\wt{s}})-(1+\xi\eta)(s-\wh{s})(\wt{s}-\wh{\wt{s}})-(\xi+\eta)\bigl(a(s\wh{s}-\wt{s}\wh{\wt{s}})
+{\epsilon_m}(s\wt{s}-\wh{s}\wh{\wt{s}})\bigr) \nn \\
& ~~\quad +a(s-\wt{s}+\wh{s}-\wh{\wt{s}})+{\epsilon_m}(s+\wt{s}-\wh{s}-\wh{\wt{s}})=0.
\end{align}
Set $(\xi,\eta)=(1,-1)$, so that $s=S(1,-1)$. Then equation \eqref{eq:h2generalclosure} reduces to
\begin{align}
\label{eq:h2closure}
(a^2-1)(s-\wt{s})(\wh{s}-\wh{\wt{s}})+a(s-\wt{s}+\wh{s}-\wh{\wt{s}})+{\epsilon_m}(s+\wt{s}-\wh{s}-\wh{\wt{s}})=0.
\end{align}
Multiplying \eqref{eq:h2closure} by $a^2-1$ and adding $a^2$ to both sides yields
\begin{equation}
\label{eq:h2factor}
\big(a+(a^2-1)(s-\wt{s})\big)\big(a+(a^2-1)(\wh{s}-\wh{\wt{s}})\big)=a^2-{\epsilon_m}(a^2-1)(s+\wt{s}-\wh{s}-\wh{\wt{s}}).
\end{equation}

We define a constant
\begin{align}
\label{eq:b2}
\beta={\epsilon_m}\big(q+(1-a^2)p/2\big) 
\end{align} 
and take the point transformation\footnote{$u=\epsilon_m(apn+\beta m+c_0)$ is the seed solution for the 
H2$^{\mathrm{a}}$ equation \eqref{H2a} with definition \eqref{eq:b2}. The form of $\beta$ implies that the parameter $q$ 
depends on $m$ (see Proposition 3.1 in \cite{WKZ2021}).}
\begin{equation}
\label{eq:u2}
u={\epsilon_m}\left(apn+\beta m+c_0+(1-a^2)ps\right),
\end{equation}
where $c_0$ is a constant. Using $\epsilon_{m+1}=-\epsilon_m$, we obtain
\begin{subequations}
\label{eq:h2differences}
\begin{align}
& u-\wt{u}=-{\epsilon_m} p\big(a+(a^2-1)(s-\wt{s})\big), \\ 
& \wh{\wt{u}}-\wh{u}=-{\epsilon_m} p\big(a+(a^2-1)(\wh{s}-\wh{\wt{s}})\big).
\end{align}
\end{subequations}
The sum of the four values of \eqref{eq:u2} is
\begin{align}
\label{eq:h2sum}
u+\wt{u}+\wh{u}+\wh{\wt{u}}={\epsilon_m}(1-a^2)p(s+\wt{s}-\wh{s}-\wh{\wt{s}})-2{\epsilon_m}\beta.
\end{align}
Multiplying the two equations in \eqref{eq:h2differences} and using \eqref{eq:h2factor} and \eqref{eq:h2sum} now yields
\begin{align}
(u-\wt{u})(\wh{\wt{u}}-\wh{u})-p(u+\wt{u}+\wh{u}+\wh{\wt{u}})=p(a^2p+2\epsilon_m\beta),
\end{align}
which is nothing but H2$^{\mathrm{a}}$, i.e.,
\begin{align}
\label{H2a}
(u-\wt{u})(\wh{\wt{u}}-\wh{u})-p(u+\wt{u}+\wh{u}+\wh{\wt{u}}+p+2q)=0.
\end{align}

For the Cauchy matrix solution to this equation, 
one has the following result.
\begin{theorem}
\label{thm:h2}
Cauchy matrix solution to the H2$^{\mathrm{a}}$ \eqref{H2a} reads
\begin{align}
\label{H2a-u2-solu}
u={\epsilon_m}\left(apn+\beta m+c_0+(1-a^2)p\tc(\bK-\bI)^{-1}(\bI+\bM)^{-1}(\bI+\bK)^{-1}\br\right)
\end{align}
with $\beta$ defined in \eqref{eq:b2}, where the elements $\bK,\bM,\br$ and $\tc$  
satisfy the DES-I \eqref{eq:des2}.  
\end{theorem}
From \eqref{eq:wave2closed}, we see that $\wh{\wh{\rho^{(1)}(k)}}=\rho^{(1)}(k)$. Hence, $\wh{\wh{\br}}=\br$, 
and Proposition \ref{prop-1} implies $\wh{\wh{\bM}}=\bM$. Consequently, $\wh{\wh{s}}=s$, and for the solution $u$, we obtain
\begin{align}
\label{eq:h2period}
\wh{\wh{u}}-u=2\beta\epsilon_m.
\end{align}

\section{Cauchy matrix approach for H3$^{\mathrm{m}}_{\delta}$}
\label{sec:h3}

\subsection{Seed and one-soliton solution to H3$^{\mathrm{m}}_{0}$}
\label{sec:btwave}

We employ an auto-BT to construct a seed solution and a one-soliton solution for H3$^{\mathrm{m}}_0$, 
following the constructions for H1$^{\mathrm{a}}$ given in \cite{MZZ2024} and for H2$^{\mathrm{a}}$ in 
\cite{WKZ2021}. In this procedure, the plane wave factor is derived, which applies to H3$^{\mathrm{m}}_{\delta}$ for general $\delta$ (see Section \ref{sec:h3solution}).

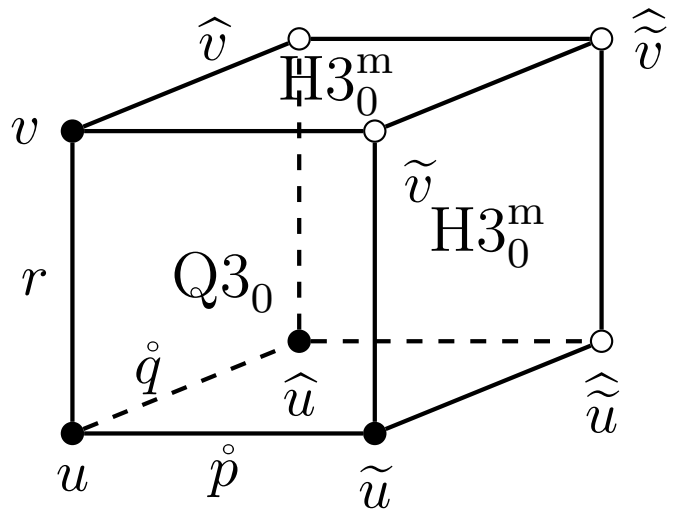
\begin{figure}[htbp]
    \centering
    \begin{tikzpicture}[scale=.5,font=\normalsize]
        \tikzstyle{nod1}= [circle, inner sep=0pt, fill=white, minimum size=4pt, draw]
        \tikzstyle{nod}= [circle, inner sep=0pt, fill=black, minimum size=4pt, draw]
        \node[nod] (u00) at (0,0) [label=below: $u$] {};
        \node[nod] (u10) at (4,0) [label=below: $\wt{u}$] {};
        \node[nod] (u01) at  (3,1.22) [label=below: $\wh{u}$] {};
        \node[nod1] (u11) at (4+3,1.22) [label=below: $\wh{\wt{u}}$] {};
        \node[nod] (v00) at (0,4) [label=left: $v$] {};
        \node[nod1] (v10) at (4,4) [label=below right: $\wt{v}$] {};
        \node[nod1] (v01) at (3,4+1.22) [label=left: $\wh{v}\ \ $] {};
        \node[nod1] (v11) at (4+3,4+1.22) [label=right: $\wh{\wt{v}}$] {};

        \draw (4/2,-.5) node {${\mathring{p}}$};
        \draw (-.5,4/2) node {$r$};
        \draw (3/2-.5,1.22/2+.25) node {${\mathring{q}}$};

        \draw[font=\large]  (4/2,4/2) node {$\mathrm{Q3}_0$};
        \draw[font=\large]  (4+3/2,4/2+1.22/2) node {$\mathrm{H3}^{\mathrm{m}}_0$};
        \draw[font=\large]  (4/2+3/2,4+1.22/2) node {$\mathrm{H3}^{\mathrm{m}}_0$};

        \draw[thick]  (u00) -- (u10) -- (u11) -- (v11) -- (v10);
        \draw[thick]  (u00) -- (v00) -- (v01) -- (v11);
        \draw[thick]  (v00) -- (v10) -- (u10);
        \draw[thick,dashed]  (u00)  -- (u01) -- (u11);
        \draw[thick,dashed]  (u01) -- (v01);
    \end{tikzpicture}
    \caption{The consistent cube for the H3$^{\mathrm{m}}_0$ and Q3$_0$.
    The equations are $\mathrm{Q3}_0$ on the front and back faces and $\mathrm{H3}^{\mathrm{m}}_0$
    on the left, right, top and bottom faces. The black dots indicate initial values.}
    \label{fig:h3btcube}
\end{figure}

We use the consistent cube in Figure \ref{fig:h3btcube} \cite{WKZ2021}, with fields $u$ and $v$ on the bottom and top faces, respectively.
The lattice parameters are $\mathring p,\mathring q$, and $r$ is the BT parameter.
The equations on the six faces are
\[
    \begin{aligned}
        & \mathrm{H3}^{\mathrm{m}}_0(u,\wt u,\wh u,\wh{\wt u};\mathring p,\mathring q)=0
        \quad(\text{bottom}),\qquad
        && \mathrm{H3}^{\mathrm{m}}_0(v,\wt v,\wh v,\wh{\wt v};\mathring p,\mathring q)=0
        \quad(\text{top}),\\
        & \mathrm{H3}^{\mathrm{m}}_0(u,v,\wh u,\wh v;r,\mathring q)=0
        \quad(\text{left}),\qquad
        && \mathrm{H3}^{\mathrm{m}}_0(\wt u,\wt v,\wh{\wt u},\wh{\wt v};r,\mathring q)=0
        \quad(\text{right}),\\
        & \mathrm{Q3}_0(\wh u,\wh{\wt u},\wh v,\wh{\wt v};\mathring p,r)=0
        \quad(\text{back}),\qquad
        && \mathrm{Q3}_0(u,\wt u,v,\wt v;\mathring p,r)=0
        \quad(\text{front}).
    \end{aligned}
\]

It is worth noting that both the bottom equation and the top equation are H3$^{\mathrm{m}}_0$. 
Hence, the front and left equations form an asymmetric auto-BT for H3$^{\mathrm{m}}_0$:
\begin{subequations}
\label{eq:BT}
\begin{align}
\label{eq:BTA}
& {\mathring{p}}(1-r^2)(uv+\wt{u}\wt{v})-r(1-{\mathring{p}}^2)(u\wt{u}+v\wt{v})-({\mathring{p}}^2-r^2)(\wt{u}v+u\wt{v})=0, \\
\label{eq:BTB}
& r(u\wh{v}+\wh{u}v)-u\wh{u}-v\wh{v}=0.
\end{align}
\end{subequations}
Introducing $v=F/G$ and $\bPhi=(F,G)^{\st}$ in \eqref{eq:BTA} and \eqref{eq:BTB}, we obtain the linear system
\begin{align}
\label{eq:h3LaxSystem}
\wt{\bPhi}=\bL\bPhi,\quad \wh{\bPhi}=\bN\bPhi,
\end{align}
where
\begin{subequations} 
\label{eq:h3LaxLM}
\begin{align}
\label{eq:h3LaxL}
\bL&=\frac{1}{u-{\mathring{p}}\wt{u}}
\begin{pmatrix}
{\mathring{p}}(1-r^2)u-({\mathring{p}}^2-r^2)\wt{u} & r({\mathring{p}}^2-1)u\wt{u}\\
r(1-{\mathring{p}}^2) & ({\mathring{p}}^2-r^2)u-{\mathring{p}}(1-r^2)\wt{u}
\end{pmatrix}, \\ 
\label{eq:h3LaxM}
\bN&=\frac{1}{u}\begin{pmatrix}r\wh{u}&-u\wh{u}\\1&-ru\end{pmatrix}.
\end{align}
\end{subequations}
The compatibility condition $\wh{\wt{\bPhi}}=\wt{\wh{\bPhi}}$, and furthermore the zero-curvature equation 
$\wh{\bL}\bN=\wt{\bN}\bL$, implies that system \eqref{eq:h3LaxSystem} together with \eqref{eq:h3LaxLM} supplies the Lax pair for H3$^{\mathrm{m}}_0$.

\begin{prop}
\label{H3-seso}
Parametrizing
\begin{align}
\label{eq:mp-al}
\mathring{p}=(\alpha+\alpha^{-1})/2,\quad r=(\kappa+\kappa^{-1})/2,
\end{align} 
the auto-BT \eqref{eq:BT} allows the seed solution
\begin{align}
\label{H3m0-seso}
u_0=d_0\alpha^n\gamma(m), \quad v_0=\kappa d_0\alpha^n\gamma(m),
\end{align}
where $d_0$ is a nonzero constant, and $\gamma(m)$ is an arbitrary function of $m$.
\end{prop}

\begin{proof}
To find a seed solution, we adopt a strategy similar to the fixed-point approach (see \cite{HZ2009}). 
Substituting $v_0=\kappa u_0$ into the auto-BT \eqref{eq:BT}, equation \eqref{eq:BTB} yields $\kappa^2-2r\kappa+1=0$, so that $r=(\kappa+\kappa^{-1})/2$. 
Equation \eqref{eq:BTA} then reduces to
\begin{align}
u_0^2+\wt{u}_0^2-2\mathring{p}u_0\wt{u}_0=0.
\end{align}
Let $\wt{u}_0=\alpha u_0$. This gives $\alpha^2-2\mathring{p}\alpha+1=0$, from which we obtain the seed solution \eqref{H3m0-seso}.
\end{proof}

From this proposition, we know that both $u_0$ and $v_0$ supply seed solutions for the H3$^{\mathrm{m}}_{0}$. Next we take 
the seed solution $u_0=d_0\alpha^n$ to construct the one-soliton solution, where we have taken $\gamma(m)=1$ for the sake of simplicity. 
\begin{prop}
The equation H3$^{\mathrm{m}}_0$ with lattice parameters \eqref{eq:mp-al}
admits the one-soliton solution
\begin{align}
\label{H3m0-1ss}
v=u_0\frac{\kappa+\kappa^{-1}\rho}{1+\rho},
\end{align}
where 
\begin{align}
\label{H3m0-pwf}
\rho=\rho_0\left(\frac{\alpha^2\kappa^2-1}{\kappa^2-\alpha^2}\right)^n\epsilon_m
\end{align} 
is the plane wave factor with constant $\rho_0$.
\end{prop}

\begin{proof}
Let
\begin{align}
\label{eq:BTcorrection}
v=u_0\bigl(\kappa+(\kappa^{-1}-\kappa)\nu\bigr).
\end{align}
Substituting \eqref{eq:BTcorrection} into \eqref{eq:BTA} and \eqref{eq:BTB} gives
\begin{subequations}
\label{eq:BTriccati}
\begin{align}
\label{eq:BTriccatiA}
\wt{\nu} &= \frac{(\alpha^2\kappa^2-1)\nu}{\kappa^2-\alpha^2+(\alpha^2-1)(\kappa^2+1)\nu},\\*
\label{eq:BTriccatiB}
\wh{\nu} &= -\frac{\nu}{1-2\nu}.
\end{align}
\end{subequations}

To solve \eqref{eq:BTriccati}, we introduce $\nu=f/g$ and have the linear system  
\begin{align}
\label{eq:BTlinear}
\binom{\wt{f}}{\wt{g}}
=\begin{pmatrix}\alpha^2\kappa^2-1&0\\(\alpha^2-1)(\kappa^2+1)&\kappa^2-\alpha^2\end{pmatrix}\binom{f}{g}, \quad
\binom{\wh{f}}{\wh{g}}=\begin{pmatrix}-1&0\\-2&1\end{pmatrix}\binom{f}{g}.
\end{align}
The two coefficient matrices commute. Subtracting the equations for $f$ from those for $g$ yields
\begin{align}
\wt{g}-\wt{f}=(\kappa^2-\alpha^2)(g-f), \quad \wh{g}-\wh{f}=g-f.
\end{align}
Assuming the first matrix is invertible, we integrate \eqref{eq:BTlinear} on $\mathbb{Z}^2$ to obtain
\begin{subequations}
\label{eq:BTiterate}
\begin{align}
& f_{n,m} = \epsilon_m(\alpha^2\kappa^2-1)^n f_{0,0}, \\
& g_{n,m} = (\kappa^2-\alpha^2)^n(g_{0,0}-f_{0,0})+\epsilon_m(\alpha^2\kappa^2-1)^n f_{0,0},
\end{align} 
\end{subequations}
where $f_{0,0}$ and $g_{0,0}$ are two nonzero constants and $g_{0,0}\neq f_{0,0}$. Substituting
\eqref{eq:BTiterate} into \eqref{eq:BTcorrection} we get the one-soliton solution \eqref{H3m0-1ss},
where $\rho$ is the plane wave factor \eqref{H3m0-pwf} and $\rho_0=f_{0,0}/(g_{0,0}-f_{0,0})$.

\end{proof}

\subsection{Derivation of the H3$^{\mathrm{m}}_{\delta}$}
\label{sec:h3solution}

To write the plane wave factor in the Cauchy matrix form, we set
\begin{align}
\label{eq:BTspectral}
b=\frac{\alpha^2-1}{\alpha^2+1},\quad k=\frac{\kappa^2-1}{\kappa^2+1}.
\end{align}
Then
\begin{align}
\label{eq:BTdictionary}
\frac{\alpha^2\kappa^2-1}{\kappa^2-\alpha^2}=\frac{k+b}{k-b}, \quad \frac{1-k}{1+k}=\kappa^{-2}.
\end{align}
For reference, parameters $b$, $\alpha$ and ${\mathring{p}}$ obtained in \eqref{eq:BTspectral} and
\eqref{eq:mp-al} satisfy
\begin{align}
\label{eq:alpharel}
\alpha^2=\frac{1+b}{1-b}, \quad \mathring{p}\alpha=\frac{1}{1-b}, \quad \frac{\mathring{p}}{\alpha}=\frac{1}{1+b}.
\end{align}

The preceding calculation gives the plane wave factor for H3$^{\mathrm{m}}_{\delta}$
\begin{align}
\label{eq:wave3}
\rho^{(2)}(k)=\rho_0^{(2)}\left(\frac{k+b}{k-b}\right)^n\epsilon_m,
\end{align}
where $\rho_0^{(2)}$ is independent of $n$ and $m$. The two shifts of $\rho^{(2)}(k)$ and the Sylvester
equation give the DES-II
\begin{subequations}
\label{eq:des3}
\begin{align}
\label{SE-H3}
& \bK\bM+\bM\bK=\br\tc,\\
\label{eq:des3-b}
& (\bK-b\bI)\wt{\br}=(\bK+b\bI)\br,\\
\label{eq:des3-c}
& \wh{\br}=-\br,
\end{align}
\end{subequations}
where $b\neq 0$. Assume $\pm b,\pm1\notin\mathcal{E}(\bK)$. Taking hat-shift of \eqref{SE-H3}
and using \eqref{eq:des3-c} as well as the Proposition \ref{prop-1}, we know $\wh{\bM}=-\bM$. Applying the
hat-shift again, we obtain
\begin{align}
\wh{\wh{\br}}=\br, \quad \wh{\wh{\bM}}=\bM, \quad \wh{\wh{S}}(\xi,\eta)=S(\xi,\eta), \quad \wh{\wh{V}}(\xi)=V(\xi).
\end{align}
These quantities are two-periodic in $m$-direction. Equations \eqref{eq:des3-b} and \eqref{eq:des3-c} imply
\begin{subequations} 
\label{eq:shiftmap}
\begin{align}
& \wh{\wt{\br}}=-(b\bI-\bK)^{-1}(b\bI+\bK)\wh{\br}=(b\bI-\bK)^{-1}(b\bI+\bK)\br, \\
& \wh{\br}=(-\bK)^{-1}\bK\br.
\end{align}
\end{subequations}
By the definition $T_x$ in \eqref{eq:Tx-r} we get $T_b f=\wh{\wt{f}}$ and $T_0 f=\wh{f}$ for quantities formed from $\bM,\br$.

Taking $x=b$ and $x=0$ in \eqref{eq:master}, respectively, gives 
\begin{subequations}
\label{eq:h3generaledges}
\begin{align}
\label{eq:h3generaledgeb}
& 1-(b+\eta)\wh{\wt{S}}(\xi,\eta)+(b-\xi)S(\xi,\eta)=\wh{\wt{V}}(\xi)V(\eta), \\
\label{eq:h3generaledgezero}
& 1-\eta\wh{S}(\xi,\eta)-\xi S(\xi,\eta)=\wh{V}(\xi)V(\eta).
\end{align}
Interchanging $\xi,\eta$ in \eqref{eq:h3generaledgeb} and \eqref{eq:h3generaledgezero} and using symmetry relation $S(\xi,\eta)=S(\eta,\xi)$, we also find      
\begin{align} 
\label{eq:S-th}
& 1-(b+\xi)\wh{\wt{S}}(\xi,\eta)+(b-\eta)S(\xi,\eta)=\wh{\wt{V}}(\eta)V(\xi), \\      
\label{eq:h3generaledgezeroswap}
& 1-\xi\wh{S}(\xi,\eta)-\eta S(\xi,\eta)=\wh{V}(\eta)V(\xi).
\end{align}
\end{subequations}
Adding \eqref{eq:h3generaledgeb} to its hat-shift version and making use of the two-periodicity in $m$-direction, we obtain
\begin{align}
\label{eq:h3generalsum}
2+(b-\xi)(S(\xi,\eta)+\wh{S}(\xi,\eta))-(b+\eta)(\wt{S}(\xi,\eta)+\wh{\wt{S}}(\xi,\eta))=\wh{\wt{V}}(\xi)V(\eta)+\wt{V}(\xi)\wh{V}(\eta).
\end{align}
Next, add \eqref{eq:h3generaledgezero} and \eqref{eq:h3generaledgezeroswap}, and apply the tilde-shift to their sum, which yields
\begin{subequations}
\label{eq:h3verticalsums}
\begin{align}
\label{eq:h3verticalmixed}
& 2-(\xi+\eta)(S(\xi,\eta)+\wh{S}(\xi,\eta))=\wh{V}(\xi)V(\eta)+\wh{V}(\eta)V(\xi), \\
\label{eq:h3verticalmixedtilde}
& 2-(\xi+\eta)(\wt{S}(\xi,\eta)+\wh{\wt{S}}(\xi,\eta))=\wh{\wt{V}}(\xi)\wt{V}(\eta)+\wh{\wt{V}}(\eta)\wt{V}(\xi).
    \end{align}
\end{subequations}
Substituting \eqref{eq:h3verticalsums} into \eqref{eq:h3generalsum} to remove the variable $S(\xi,\eta)$, then we get 
\begin{align}
\label{eq:h3generalmixed}
& (\xi+\eta)(V(\eta)\wh{\wt{V}}(\xi)+\wh{V}(\eta)\wt{V}(\xi))-(\xi-b)(V(\eta)\wh{V}(\xi)+V(\xi)\wh{V}(\eta)) \nn \\
& \quad -(b+\eta)(\wh{\wt{V}}(\xi)\wt{V}(\eta)+\wh{\wt{V}}(\eta)\wt{V}(\xi))=0. 
\end{align}
Setting $\xi=\eta=1$ in \eqref{eq:h3generalmixed} and dividing by $2$ yields
\begin{align}
\label{eq:diagW}
V(1)\wh{\wt{V}}(1)+\wt{V}(1)\wh{V}(1)-(1-b)V(1)\wh{V}(1)-(1+b)\wt{V}(1)\wh{\wt{V}}(1)=0,
\end{align}
which is of form 
\begin{align}
\label{eq:componentplus}
\mathring{p}\alpha(V(1)\wh{\wt{V}}(1)+\wt{V}(1)\wh{V}(1))-V(1)\wh{V}(1)-\alpha^2\wt{V}(1)\wh{\wt{V}}(1)=0,
\end{align}
in light of the relation \eqref{eq:alpharel}.
Similarly, setting $\xi=\eta=-1$ in \eqref{eq:h3generalmixed} and multiplying by $-\mathring{p}\alpha/2$ gives 
\begin{align}
\label{eq:componentminus}
\mathring{p}\alpha(V(-1)\wh{\wt{V}}(-1)+\wt{V}(-1)\wh{V}(-1))-\alpha^{2}V(-1)\wh{V}(-1)-\wt{V}(-1)\wh{\wt{V}}(-1)=0.
\end{align}
It follows that $\alpha^nV(1)$ and $\alpha^{-n}V(-1)$ each solve \eqref{eq:h3} for $\delta=0$.

We next combine these two variables. For opposite parameter values $(\xi,\eta)=(1,-1)$, write $s=S(1,-1)$. The equations \eqref{eq:h3generaledges}
reduce to
\begin{subequations}
\label{eq:mixededges}
\begin{align}
\label{eq:mixedaplus}
& 1+(b-1)(s-\wh{\wt{s}})=\wh{\wt{V}}(1)V(-1), \\
\label{eq:mixedaminus}
& 1+(b+1)(s-\wh{\wt{s}})=\wh{\wt{V}}(-1)V(1), \\
\label{eq:mixedzeroplus}
& 1-(s-\wh{s})=\wh{V}(1)V(-1), \\
\label{eq:mixedzerominus}
& 1+(s-\wh{s})=\wh{V}(-1)V(1).
\end{align}
\end{subequations}
By straightforward calculations, from \eqref{eq:mixededges} we have 
\begin{subequations}
\begin{align}
\label{eq:verticalcross}
& V(1)\wh{V}(-1)+V(-1)\wh{V}(1)=2, \\
\label{eq:verticalskew}
& V(1)\wh{V}(-1)-V(-1)\wh{V}(1)=2(s-\wh{s}), \\
\label{eq:diagonalcross}
& \alpha^{-1}V(1)\wh{\wt{V}}(-1)+\alpha V(-1)\wh{\wt{V}}(1)=2{\mathring{p}}, \\
\label{eq:diagonalskew}
& \alpha V(-1)\wh{\wt{V}}(1)-\alpha^{-1}V(1)\wh{\wt{V}}(-1)=2{\mathring{p}} b-2\mathring{p}^{-1}(s-\wh{\wt{s}}).
    \end{align}
\end{subequations}

\begin{theorem}
\label{thm:h3}
The Cauchy matrix type solution of H3$^{\mathrm{m}}_{\delta}$ \eqref{eq:h3} is given by the formula
\begin{align}
\label{eq:u3}
u=(A+{\epsilon_m} B)\alpha^nV(1)+(C+{\epsilon_m} D)\alpha^{-n}V(-1),
\end{align}
where $V(\pm1)=1-\tc(\bK\pm\bI)^{-1}(\bI+\bM)^{-1}\br$ with elements determined by DES-II \eqref{eq:des3}.
Here $b,\alpha,{\mathring{p}}$ are related by \eqref{eq:alpharel} and $A,B,C$ and $D$ are constants subject to the single constraint:
\begin{align}
\label{eq:constraint}
AC-BD=-\delta{\mathring{q}}/4.
\end{align}
\end{theorem}
\begin{proof}
Let $X=\alpha^nV(1)$ and $Y=\alpha^{-n}V(-1)$. By \eqref{eq:componentplus}
and \eqref{eq:componentminus}, each satisfies \eqref{eq:h3} with
$\delta=0$. A tilde-shift preserves ${\epsilon_m}$ and a hat-shift reverses its sign, so \eqref{eq:u3} gives the values
at the four vertices
\begin{subequations}
\label{eq:h3fourvalues}
\begin{align}
\label{eq:h3fourvaluesu}
& u=(A+{\epsilon_m} B)X+(C+{\epsilon_m} D)Y,\\
\label{eq:h3fourvaluest}
& \wt{u}=(A+{\epsilon_m} B)\wt{X}+(C+{\epsilon_m} D)\wt{Y},\\
\label{eq:h3fourvaluesh}
& \wh{u}=(A-{\epsilon_m} B)\wh{X}+(C-{\epsilon_m} D)\wh{Y},\\
\label{eq:h3fourvaluesth}
& \wh{\wt{u}}=(A-{\epsilon_m} B)\wh{\wt{X}}+(C-{\epsilon_m} D)\wh{\wt{Y}}.
\end{align}
\end{subequations}
The two mixed coefficient products are
\begin{subequations}
\begin{align}
& (A+{\epsilon_m} B)(C-{\epsilon_m} D)=AC-BD-{\epsilon_m}(AD-BC), \\
& (A-{\epsilon_m} B)(C+{\epsilon_m} D)=AC-BD+{\epsilon_m}(AD-BC).
\end{align}
\end{subequations}
Every quadratic term in \eqref{eq:h3} contains exactly one factor shifted in $m$. Thus the terms involving $X$ alone
have the common coefficient $A^2-B^2$, and those involving $Y$ alone have the coefficient $C^2-D^2$. Both groups vanish
by \eqref{eq:componentplus} and \eqref{eq:componentminus}. Collecting the mixed products leads to
\begin{align}
\label{eq:h3expand}
\mathring{p}(u\wh{\wt{u}}+\wt{u}\wh{u})-u\wh{u}-\wt{u}\wh{\wt{u}}
=(AC-BD)\mathcal{A}+{\epsilon_m}(AD-BC)\mathcal{B},
\end{align}
where
\begin{subequations}
\begin{align}
\label{eq:crosssymmetric}
& \mathcal{A}={\mathring{p}}(X\wh{\wt{Y}}+Y\wh{\wt{X}}+\wt{X}\wh{Y}+\wt{Y}\wh{X})-X\wh{Y}-Y\wh{X}-\wt{X}\wh{\wt{Y}}-\wt{Y}\wh{\wt{X}},\\*
\label{eq:crossalternating}
& \mathcal{B}={\mathring{p}}(Y\wh{\wt{X}}-X\wh{\wt{Y}}-\wt{X}\wh{Y}+\wt{Y}\wh{X})+X\wh{Y}-Y\wh{X}+\wt{X}\wh{\wt{Y}}-\wt{Y}\wh{\wt{X}}.
\end{align}
\end{subequations}
For $\mathcal{A}$, the sum $X\wh{\wt{Y}}+Y\wh{\wt{X}}$ is $2{\mathring{p}}$ by \eqref{eq:diagonalcross}. The hat-shift
of \eqref{eq:diagonalcross} gives $\wt{X}\,\wh{Y}+\wt{Y}\,\wh{X}=2{\mathring{p}}$ by two-periodicity, and
\eqref{eq:verticalcross} together with its tilde-shift gives
$X\wh{Y}+Y\wh{X}=\wt{X}\,\wh{\wt{Y}}+\wt{Y}\,\wh{\wt{X}}=2$. Hence $\mathcal{A}=4({\mathring{p}}^2-1)$.

For $\mathcal{B}$, subtract the hat-shift of \eqref{eq:diagonalskew} from the unshifted relation, multiply by
${\mathring{p}}$, and add \eqref{eq:verticalskew} and its tilde-shift. This gives
\begin{align}
\mathcal{B}=-2\bigl((s-\wh{\wt{s}})-(\wh{s}-\wt{s})\bigr)+2(s-\wh{s})+2(\wt{s}-\wh{\wt{s}})=0.
\end{align}
Substituting these values of $\mathcal{A}$ and $\mathcal{B}$ into \eqref{eq:h3expand} gives
\begin{align}
\label{eq:fullresidual}
\mathring{p}(u\wh{\wt{u}}+\wt{u}\wh{u})-u\wh{u}-\wt{u}\wh{\wt{u}}=4(AC-BD)(\mathring{p}^2-1).
\end{align}
By \eqref{eq:constraint}, the right-hand side of \eqref{eq:fullresidual} equals
$-\delta\mathring{q}(\mathring{p}^2-1)$. Moving it to the left gives precisely \eqref{eq:h3}.
Thus the verification is finished.
\end{proof}

Table 1 collects the lattice shifts used above. Each value of $x$ follows from the corresponding column
relation by comparison with \eqref{eq:Tx-r}.
\begingroup
\begin{table}[htbp]
\label{tab:shifts}
\centering\normalsize
\begin{tabular}{cccc}
        \hline
        Equation & $x$ & $T_x f$ & Lattice value\\
        \hline
        $\mathrm{H2}^{\mathrm{a}}$ & $a$ & $\wt{f}$ & $f_{n+1,m}$\\ $\mathrm{H2}^{\mathrm{a}}$ & $-\epsilon_m$ & $\wh{f}$ &
        $f_{n,m+1}$\\ $\mathrm{H3}^{\mathrm{m}}_{\delta}$ & $b$ & $\wh{\wt{f}}$ & $f_{n+1,m+1}$\\
        $\mathrm{H3}^{\mathrm{m}}_{\delta}$ & $0$ & $\wh{f}$ & $f_{n,m+1}$\\
        \hline
    \end{tabular}
\caption{Lattice shifts in the scalar identity \eqref{eq:master}.}
\end{table}
\endgroup

\section{Exact solutions}
\label{sec:explicit}

We use Theorems~\ref{thm:h2} and~\ref{thm:h3} to construct explicit solutions. A similarity transformation takes $\bK$
to its Jordan form $\Ga$ and preserves both the DESs and the functions $S(\xi,\eta),V(\xi)$ \cite{ZZ2013}. We retain the
notation $\bM,\br,\tc$ for the transformed quantities. The common Sylvester equation becomes
\begin{equation}
    \label{eq:canonicalSE}
    \Ga\bM+\bM\Ga=\br\tc.
\end{equation}
The DES-I for $\mathrm{H2}^{\mathrm{a}}$ is completed by
\begin{subequations}
    \label{eq:canonical2}
    \begin{align}
        & (a\bI-\Ga)\wt{\br}=(a\bI+\Ga)\br,\\*
        & ({\epsilon_m}\bI+\Ga)\wh{\br}=({\epsilon_m}\bI-\Ga)\br,
    \end{align}
\end{subequations}
whereas for $\mathrm{H3}^{\mathrm{m}}_{\delta}$ the remaining equations are
\begin{subequations}
    \label{eq:canonical3}
    \begin{align}
        & (\Ga-b\bI)\wt{\br}=(\Ga+b\bI)\br,\\*
        & \wh{\br}=-\br.
    \end{align}
\end{subequations}
We impose $\mathcal{E}(\Ga)\cap\mathcal{E}(-\Ga)=\varnothing$, together with $\pm a,\pm1\notin\mathcal{E}(\Ga)$ for
$\mathrm{H2}^{\mathrm{a}}$ and $\pm b,\pm1\notin\mathcal{E}(\Ga)$ for $\mathrm{H3}^{\mathrm{m}}_{\delta}$. Following
\cite{ZZ2013}, we factorize $\bM$ as $\bF\bG\bH$ and consider the diagonal, Jordan-block and diagonal-Jordan-block mixed
forms of $\Ga$.

\subsection{Plane wave factor and matrix notation}
\label{sec:notations}

For each spectral parameter $k_i$, let $\rho_i^{(1)}$ and $\rho_i^{(2)}$ denote the plane wave factors for
$\mathrm{H2}^{\mathrm{a}}$ and $\mathrm{H3}^{\mathrm{m}}_{\delta}$, respectively. Equations \eqref{eq:wave2closed}
and~\eqref{eq:wave3} imply
\begin{subequations}
    \label{eq:notationwaves}
    \begin{align}
        \label{eq:wavechoice1}
        & \rho_i^{(1)}=\rho_{i,0}^{(1)}
        \left(\frac{a+k_i}{a-k_i}\right)^n
        \left(\frac{{\epsilon_m}-k_i}{{\epsilon_m}+k_i}\right)^{({\epsilon_m}-1)/2},\\
        \label{eq:wavechoice2}
        & \rho_i^{(2)}=\rho_{i,0}^{(2)}
        \left(\frac{k_i+b}{k_i-b}\right)^n{\epsilon_m}.
    \end{align}
\end{subequations}
The spectral parameters $k_i$, the phase parameters $\rho_{i,0}^{(\nu)}$ and the constants $c_i$ in $\tc$ may be chosen
separately for the two equations. All are independent of $n$ and $m$.

We first introduce some notation, where usually the subscripts $_D$ and $_J$ correspond to
the cases of $\Ga$ being diagonal and being of Jordan-block, respectively. The label $\nu$ on $\br_{\ty{D}},\br_{\ty{J}},\bF_{\ty{D}},\bF_{\ty{J}}$
specifies the plane wave factor.
\begin{subequations}
\label{eq:notations}
\begin{align}
\label{eq:rD}
& N\mathrm{\hbox{-}th~order~vector:}\quad
\br_{\ty{D}}^{\tyb{N}}(\nu;\{k_i\}_{1}^{N})=(\rho_1^{(\nu)},\rho_2^{(\nu)},\ldots,\rho_N^{(\nu)})^{\st},\\
\label{eq:rJ}
& N\mathrm{\hbox{-}th~order~vector:}\quad
\br_{\ty{J}}^{\tyb{N}}(\nu;k_1)=\left(\rho_1^{(\nu)},\frac{\partial_{k_1}\rho_1^{(\nu)}}{1!},\ldots,
\frac{\partial_{k_1}^{N-1}\rho_1^{(\nu)}}{(N-1)!}\right)^{\st},\\
\label{eq:GammaD}
& \text{$N\times N$ matrix:}\quad
\Ga_{\ty{D}}^{\tyb{N}}(\{k_i\}_{1}^{N})=\operatorname{diag}(k_1,k_2,\ldots,k_N),\\
\label{eq:GammaJ}
& \text{$N\times N$ matrix:}\quad
\Ga_{\ty{J}}^{\tyb{N}}(k_1)=
\begin{pmatrix}
k_1 & 0 & \cdots & 0\\
1 & k_1 & \ddots & \vdots\\
0 & \ddots & \ddots & 0\\
0 & \cdots & 1 & k_1
\end{pmatrix},\\
\label{eq:FD}
& \text{$N\times N$ matrix:}\quad
\bF_{\ty{D}}^{\tyb{N}}(\nu;\{k_i\}_{1}^{N})=\operatorname{diag}(\rho_1^{(\nu)},\rho_2^{(\nu)},\ldots,\rho_N^{(\nu)}),\\
\label{eq:HD}
& \text{$N\times N$ matrix:}\quad
\bH_{\ty{D}}^{\tyb{N}}(\{c_i\}_{1}^{N})=\operatorname{diag}(c_1,c_2,\ldots,c_N),\\
\label{eq:FJ}
& \bF_{\ty{J}}^{\tyb{N}}(\nu;k_1)=
\begin{pmatrix}
\rho_1^{(\nu)} & 0 & 0 & \cdots & 0\\[2pt]
\frac{\partial_{k_1}\rho_1^{(\nu)}}{1!} & \rho_1^{(\nu)} & 0 & \cdots & 0\\[3pt]
\frac{\partial_{k_1}^{2}\rho_1^{(\nu)}}{2!} & \frac{\partial_{k_1}\rho_1^{(\nu)}}{1!} & \rho_1^{(\nu)} & \cdots & 0\\[3pt]
\vdots & \vdots & \vdots & \ddots & \vdots\\[2pt]
\frac{\partial_{k_1}^{N-1}\rho_1^{(\nu)}}{(N-1)!} & \frac{\partial_{k_1}^{N-2}\rho_1^{(\nu)}}{(N-2)!} & \frac{\partial_{k_1}^{N-3}\rho_1^{(\nu)}}{(N-3)!} & \cdots & \rho_1^{(\nu)}
\end{pmatrix},\\
\label{eq:HJ}
& \bH_{\ty{J}}^{\tyb{N}}(\{c_i\}_{1}^{N})=
\begin{pmatrix}
c_1 & c_2 & \cdots & c_{N-1} & c_N\\
c_2 & c_3 & \cdots & c_N & 0\\
\vdots & \vdots & \cdots & \vdots & \vdots\\
c_{N-1} & c_N & \cdots & 0 & 0\\
c_N & 0 & \cdots & 0 & 0
\end{pmatrix},\\
\label{eq:GD}
& \bG_{\ty{D}}^{\tyb{N}}(\{k_i\}_{1}^{N})=(g_{i,j})_{N\times N},\quad
g_{i,j}=\frac{1}{k_i+k_j},\\
\label{eq:GDJ}
& \bG_{\ty{DJ}}^{[N_1,N_2]}(\{k_i\}_{1}^{N_1};\ell)=(g_{i,j})_{N_1\times N_2},\quad
g_{i,j}=-\left(\frac{-1}{k_i+\ell}\right)^j,\\
\label{eq:Gblocks}
& \bG_{\ty{JJ}}^{[N_1,N_2]}(k;\ell)=(g_{i,j})_{N_1\times N_2},\quad
g_{i,j}=C_{i+j-2}^{i-1}\frac{(-1)^{i+j}}{(k+\ell)^{i+j-1}},\\
\label{eq:GJnotation}
& \bG_{\ty{J}}^{\tyb{N}}(k)=\bG_{JJ}^{[N,N]}(k;k)=(g_{i,j})_{N\times N},\quad
g_{i,j}=C_{i+j-2}^{i-1}\frac{(-1)^{i+j}}{(2k)^{i+j-1}},
\end{align}
\end{subequations}
where $C_j^i=\frac{j!}{i!(j-i)!}$ for $0\leqslant i\leqslant j$. 

\subsection{Solutions of the canonical DESs}
\label{sec:canonicalsolutions}

Now we consider three types of solution: soliton solutions, Jordan-block solutions, and mixed soliton-Jordan-block solutions, for 
H2$^{\mathrm{a}}$ and H3$^{\mathrm{m}}_{\delta}$. These correspond to $\Ga$ being a diagonal matrix, a Jordan-block matrix, and 
a general matrix with mixed diagonal and Jordan-block structures, respectively. Let us list them case by case.

\noindent\textbf{(1) Diagonal form.}
When
\begin{align}
    \Ga=\Ga_{\ty{D}}^{\tyb{N}}(\{k_i\}_{1}^{N}),
\end{align}
we have
\begin{align}
\label{eq:diagonalform}
& \br=\br_{\ty{D}}^{\tyb{N}}(\nu;\{k_i\}_{1}^{N}), \quad \bM=\bF\bG\bH,
\end{align}
where
\begin{align}
\label{eq:diagonalFGH}
\bF=\bF_{\ty{D}}^{\tyb{N}}(\nu;\{k_i\}_{1}^{N}), \quad
\bG=\bG_{\ty{D}}^{\tyb{N}}(\{k_i\}_{1}^{N}), \quad
\bH=\bH_{\ty{D}}^{\tyb{N}}(\{c_i\}_{1}^{N}).
\end{align}
Substituting these into the solution formulas given in Theorems \ref{thm:h2} and \ref{thm:h3} yields the multisoliton solutions.

\noindent\textbf{(2) Jordan-block form.}
When
\begin{align}
\Ga=\Ga_{\ty{J}}^{\tyb{N}}(k_1),
\end{align}
we have
\begin{align}
\label{eq:Jordanform}
\br=\br_{\ty{J}}^{\tyb{N}}(\nu;k_1),\quad \bM=\bF\bG\bH, 
\end{align}
where
\begin{align}
\label{eq:JordanFGH}
\bF=\bF_{\ty{J}}^{\tyb{N}}(\nu;k_1), \quad \bG=\bG_{\ty{J}}^{\tyb{N}}(k_1), \quad \bH=\bH_{\ty{J}}^{\tyb{N}}(\{c_i\}_{1}^{N}).
\end{align}
These matrices yield the Jordan-block solutions. 

\medskip\noindent\textbf{(3) Diagonal-Jordan-block mixed form.}
Let $N=\sum_{l=1}^sN_l$, with the first block diagonal and the remaining blocks of Jordan form, as in \cite{ZZ2013}.
Write $\ell_j=k_{N_1+j-1}$ for $j=2,3,\ldots,s$. Set
\begin{equation}
\label{eq:mixedGamma}
\Ga=\operatorname{diag}\bigl(\Ga_{\ty{D}}^{\tyb{N$_1$}}(\{k_i\}_{1}^{N_1}),
\Ga_{\ty{J}}^{\tyb{N$_2$}}(\ell_2),\ldots,\Ga_{\ty{J}}^{\tyb{N$_s$}}(\ell_s)\bigr).
\end{equation}
Then
\begin{equation}
\label{eq:mixedrM}
\br=\begin{pmatrix}
\br_{\ty{D}}^{\tyb{N$_1$}}(\nu;\{k_i\}_{1}^{N_1})\\
\br_{\ty{J}}^{\tyb{N$_2$}}(\nu;\ell_2)\\
\vdots\\
\br_{\ty{J}}^{\tyb{N$_s$}}(\nu;\ell_s)
\end{pmatrix},\quad \bM=\bF\bG\bH,
\end{equation}
where
\begin{subequations}
\begin{align}
\label{eq:mixedF}
& \bF=\operatorname{diag}\bigl(\bF_{\ty{D}}^{\tyb{N$_1$}}(\nu;\{k_i\}_{1}^{N_1}),\bF_{\ty{J}}^{\tyb{N$_2$}}(\nu;\ell_2),\ldots,
\bF_J^{\tyb{N$_s$}}(\nu;\ell_s)\bigr),\\
\label{eq:mixedH}
& \bH=\operatorname{diag}\bigl(\bH_{\ty{D}}^{\tyb{N$_1$}}(\{c_{1,i}\}_{1}^{N_1}),\bH_{\ty{J}}^{\tyb{N$_2$}}(\{c_{2,i}\}_{1}^{N_2}),\ldots,
\bH_{\ty{J}}^{\tyb{N$_s$}}(\{c_{s,i}\}_{1}^{N_s})\bigr).
\end{align}
\end{subequations}
The constants $c_{j,i}~(i=1,2,\ldots,N_j)$, form the $j$th block of $\tc$. The symmetric block
matrix $\bG=(\bG_{i,j})_{1\le i,j\le s}$ is given by
\begin{equation}
\label{eq:mixedGnotation}
\begin{aligned}
& \bG_{1,1}=\bG_{\ty{D}}^{\tyb{N$_1$}}(\{k_i\}_{1}^{N_1}),\\
& \bG_{1,j}=\bG_{j,1}^{\st}=\bG_{\ty{DJ}}^{\tyb{N$_1$,N$_j$}}(\{k_i\}_{1}^{N_1};\ell_j),\quad 2\leqslant j\leqslant s,\\
& \bG_{i,j}=\bG_{j,i}^{\st}=\bG_{\ty{JJ}}^{\tyb{N$_i$,N$_j$}}(\ell_i;\ell_j),\quad 2\leqslant i,j\leqslant s.
\end{aligned}
\end{equation}
This block construction gives the soliton-Jordan-block mixed solutions. The diagonal part may be omitted by setting
$N_1=0$ and removing the corresponding blocks.

\subsection{Connection with $\tau$ function}
\label{sec:determinants}

In this part, we seek the connections between variables $S(1,-1)$, $V(\xi)$ and 
$\tau$ function.
\begin{prop}
\label{prop-5}
For the scalar functions 
\begin{subequations}
\label{eq:SV-tau}
\begin{align}
\label{eq:S-tau}
& S(1,-1)=\tc(\Ga-\bI)^{-1}(\bI+\bM)^{-1}(\bI+\Ga)^{-1}\br,\\
\label{eq:V-tau}
& V(\xi)=1-\tc(\bI+\bM)^{-1}(\xi\bI+\Ga)^{-1}\br,
\end{align}
\end{subequations}
where $\Ga, \bM, \br, \tc$ are formulated by the
Sylvester equation \eqref{eq:canonicalSE} and $\br$ obeys the shift relation \eqref{eq:canonical2} or \eqref{eq:canonical3}, we have
\begin{align}
\label{eq:detobservables}
S(1,-1)=\sigma/\tau,\quad V(\xi)=\theta(\xi)/\tau,
\end{align}
where
\begin{subequations}
\label{de-tau}
\begin{align}
\label{eq:tau}
& \tau=\det(\bI+\bM),\\
\label{eq:gxi}
& \theta(\xi)=\det\big(\bI+(\xi\bI-\Ga)(\xi\bI+\Ga)^{-1}\bM\big),\\
\label{eq:gS}
& \sigma=-\det
\begin{pmatrix}
\bI+\bM & (\bI+\Ga)^{-1}\br\\
\tc(\Ga-\bI)^{-1} & 0
\end{pmatrix}.
\end{align}
\end{subequations}
\end{prop}

\begin{proof}
Let us first consider the variable $S(1,-1)$. Perform block Gaussian elimination by multiplying on the right:
\begin{align}
& \begin{pmatrix}
\bI+\bM & (\bI+\Ga)^{-1}\br\\
\tc(\Ga-\bI)^{-1} & 0
\end{pmatrix}\begin{pmatrix} 
\bI & \bm -(\bI+\bM)^{-1}(\bI+\Ga)^{-1}\br \\ 
0 & 1
\end{pmatrix}
\nn \\
& \qquad\qquad =\begin{pmatrix} \bI+\bM & 0 \\ \tc(\Ga-\bI)^{-1} & -\tc(\Ga-\bI)^{-1}(\bI+\bM)^{-1}(\bI+\Ga)^{-1}\br\end{pmatrix}.
\end{align}
Noting that the right multiplier has determinant $1$. Thus taking determinants leads to the first relation in \eqref{eq:detobservables}. 

Next we focus on the second relation in \eqref{eq:detobservables}. In fact,
\begin{align*}
\theta(\xi) &=\det\big(\bI+(\xi\bI-\Ga)(\xi\bI+\Ga)^{-1}\bM\big) \nn \\    
& =\det\big(\bI+(\xi\bI+\Ga)^{-1}\bM(\xi\bI-\Ga)\big) \nn \\
& =\det\big(\bI+\bM-(\xi\bI+\Ga)^{-1}\br\tc\big)\nn \\
& =\det(\bI+\bM)\big(1-\tc(\bI+\bM)^{-1}(\xi\bI+\Ga)^{-1}\br\big) \nn \\
& = \det(\bI+\bM)V(\xi),
\end{align*}
where we have used the Weinstein--Aronszajn formula
$\det(\bI+\bm{P}\bm{Q})=\det(\bI+\bm{Q}\bm{P})$ (see Appendix D in \cite{HJN2016}) and the Sylvester equation \eqref{eq:canonicalSE}.
\end{proof}

Finally, substitution in Theorems~\ref{thm:h2} and~\ref{thm:h3} gives the two solutions
\begin{subequations}
\label{eq:detu23}
\begin{align}
\label{eq:detu2}
& u_1={\epsilon_m}\left(apn+\beta m+c_0+(1-a^2)p\sigma_1/\tau_1\right),\\
\label{eq:detu3}
& u_2=\big((A+{\epsilon_m} B)\alpha^n \theta_2(1)+(C+{\epsilon_m} D)\alpha^{-n}\theta_2(-1)\big)/\tau_2, \quad AC-BD=-\delta{\mathring{q}}/4.
\end{align}
\end{subequations}
The subscript $\nu$ on each determinant specifies the plane wave factor used to form $\bM$ and $\br$. Here $u_1$ uses $\rho^{(1)}$
and $u_2$ uses $\rho^{(2)}$.

\subsection{Low-order solutions and graphical illustrations}
\label{sec:examples}

Now we investigate the explicit expressions for some low-order solutions and graphical illustrations.
We mainly focus on the one-soliton solution, two-soliton solution, the simplest Jordan-block solution and the simplest soliton-Jordan-block mixed solution. 
For simplicity, we introduce some notation below
\begin{align}
d_i=\frac{2k_i}{k_i^2-1}, \quad h_i(\xi)=\frac{\xi-k_i}{\xi+k_i}, \quad 
x_i^{(\nu)}=\frac{c_i\rho_i^{(\nu)}}{2k_i}, \quad \mathcal{A}_{12}=\left(\frac{k_1-k_2}{k_1+k_2}\right)^2,
\end{align}
where $\rho_{i}^{(\nu)},~(\nu=1,2)$ are plane wave factors defined in \eqref{eq:notationwaves}. In addition, we require that the constants $A,B,C$ and $D$
appearing in solution $u_2$ satisfy the constraint \eqref{eq:constraint}.
 
\subsubsection{Some low-order solutions}

To illustrate the structure of the determinants in \eqref{de-tau}, we evaluate them explicitly for several low-order cases, 
yielding the one-soliton, two-soliton, simplest Jordan-block and simplest soliton-Jordan-block mixed solutions.

\noindent\textit{One-soliton solution.}
For $\Ga=k_1$, the determinants for each equation are
\begin{align}
\label{eq:onewave}
\tau_\nu=1+x_1^{(\nu)}, \quad \sigma_\nu=d_1x_1^{(\nu)}, \quad \theta_\nu(\xi)=1+h_1(\xi)x_1^{(\nu)}.
\end{align}
Hence the one-soliton solutions are
\begin{subequations}
\begin{align}
\label{eq:onesolution2}
& u_1=\epsilon_m\left(apn+\beta m+c_0+(1-a^2)p\frac{d_1x_1^{(1)}}{1+x_1^{(1)}}\right),\\
\label{eq:onesolution3}
& u_2=\frac{(A+{\epsilon_m} B)\alpha^n(1+h_1(1)x_1^{(2)})+(C+{\epsilon_m} D)\alpha^{-n}(1+h_1(-1)x_1^{(2)})}{1+x_1^{(2)}}.
\end{align}
\end{subequations}

\noindent\textit{Two-soliton solutions.}
For $\Ga=\operatorname{diag}(k_1,k_2)$, the determinants for each equation are
\begin{subequations}
\label{eq:twowave}
\begin{align}
& \tau_\nu=1+x_1^{(\nu)}+x_2^{(\nu)}
+\mathcal{A}_{12}x_1^{(\nu)}x_2^{(\nu)},\\
& \sigma_\nu=d_1x_1^{(\nu)}+d_2x_2^{(\nu)}
+(d_1+d_2)\mathcal{A}_{12}x_1^{(\nu)}x_2^{(\nu)},\\
& \theta_\nu(\xi)=1+h_1(\xi)x_1^{(\nu)}+h_2(\xi)x_2^{(\nu)}
+h_1(\xi)h_2(\xi)\mathcal{A}_{12}x_1^{(\nu)}x_2^{(\nu)}.
\end{align}
\end{subequations}
The two-soliton solutions are therefore
\begin{subequations}
\begin{align}
\label{eq:twosolution1}
& u_1=\epsilon_m\left(apn+\beta m+c_0+(1-a^2)p\frac{d_1x_1^{(1)}+d_2x_2^{(1)}
+(d_1+d_2)\mathcal{A}_{12}x_1^{(1)}x_2^{(1)}}{1+x_1^{(1)}+x_2^{(1)}+\mathcal{A}_{12}x_1^{(1)}x_2^{(1)}}\right), \\
& u_2=\frac{(A+{\epsilon_m} B)\alpha^n(1+h_1(1)x_1^{(2)}+h_2(1)x_2^{(2)}
+h_1(1)h_2(1)\mathcal{A}_{12}x_1^{(2)}x_2^{(2)})}{1+x_1^{(2)}+x_2^{(2)}+\mathcal{A}_{12}x_1^{(2)}x_2^{(2)}} \nn \\
\label{eq:twosolution2}
& \qquad+\frac{(C+{\epsilon_m} D)\alpha^{-n}(1+h_1(-1)x_1^{(2)}+h_2(-1)x_2^{(2)}
+h_1(-1)h_2(-1)\mathcal{A}_{12}x_1^{(2)}x_2^{(2)})}{1+x_1^{(2)}+x_2^{(2)}+\mathcal{A}_{12}x_1^{(2)}x_2^{(2)}}.
\end{align}
\end{subequations}

\noindent\textit{The simplest Jordan-block solution.}
For $\Ga=\Ga_J^{[2]}(k_1)$, the matrices are
\begin{align}
    \label{eq:jordan2}
    \bF=
    \begin{pmatrix}
        \rho_1^{(\nu)} & 0\\
        \partial_{k_1}\rho_1^{(\nu)} & \rho_1^{(\nu)}
    \end{pmatrix},\quad
    \bG=
    \begin{pmatrix}
        (2k_1)^{-1} & -(4k_1^2)^{-1}\\
        -(4k_1^2)^{-1} & (4k_1^3)^{-1}
    \end{pmatrix},\quad
    \bH=
    \begin{pmatrix}
        c_1 & c_2\\
        c_2 & 0
    \end{pmatrix}.
\end{align}
We now introduce the logarithmic derivatives
\begin{align}
\eta_\rho^{(\nu)}(k_1)=\frac{\partial_{k_1}\rho^{(\nu)}(k_1)}{\rho^{(\nu)}(k_1)}, \quad \nu=1,2.
\end{align}
Logarithmic differentiation of \eqref{eq:wave2closed} and \eqref{eq:wave3} yields
\begin{equation}
    \label{eq:etaj}
    \eta_\rho^{(1)}(k_1)=\frac{2an}{a^2-k_1^2}
    -\frac{1-{\epsilon_m}}{1-k_1^2},\quad
    \eta_\rho^{(2)}(k_1)=\frac{2bn}{b^2-k_1^2}.
\end{equation}
Substituting $\partial_{k_1}\rho_1^{(\nu)}=\rho_1^{(\nu)}\eta_\rho^{(\nu)}(k_1)$ in $\bF$ and expanding the determinants gives
\begin{subequations}
\label{eq:tausithJ}
    \begin{align}
        \label{eq:tauJ}
        & \tau_{\nu}
        =1+\rho_1^{(\nu)}
        \left(\frac{c_1+c_2\eta_\rho^{(\nu)}(k_1)}{2k_1}-\frac{c_2}{2k_1^2}\right)
        -\frac{c_2^2(\rho_1^{(\nu)})^2}{16k_1^4},\\
        \label{eq:gSJ}
        & \sigma_{\nu}
        =\rho_1^{(\nu)}
        \left(\frac{c_1+c_2\eta_\rho^{(\nu)}(k_1)}{k_1^2-1}
        -\frac{2k_1c_2}{(k_1^2-1)^2}\right)
        -\frac{c_2^2(\rho_1^{(\nu)})^2}{4k_1^3(k_1^2-1)},\\
        \label{eq:gJ}
        & \theta_{\nu}(\xi)
        =1+\frac{\rho_1^{(\nu)}h_1(\xi)}{2k_1}
        \left(c_1+c_2\eta_\rho^{(\nu)}(k_1)-\frac{c_2}{k_1}\right)
        -\frac{c_2\xi\rho_1^{(\nu)}}{k_1(\xi+k_1)^2}
        -\frac{h^2_1(\xi)c_2^2(\rho_1^{(\nu)})^2}{16k_1^4},
    \end{align}
\end{subequations}
which yield the simplest Jordan-block solution by taking them into \eqref{eq:detu23}.

\noindent\textit{The simplest diagonal-Jordan-block mixed solution.}
In the case of $\Ga=\operatorname{diag}\bigl(k_1,\Ga_J^{[2]}(k_2)\bigr)$ with $k_1\ne k_2$, we have
\begin{align}
\br=\bigl(\rho_1^{(\nu)},\rho_2^{(\nu)},\rho_2^{(\nu)}\eta_\rho^{(\nu)}(k_2)\bigr)^{\st}, \quad \tc=(c_1,c_2,c_3).
\end{align}
Here $c_1$ corresponds to the diagonal block and $c_2,c_3$ to the Jordan block.
 Replacing $k_1$ by $k_2$ in \eqref{eq:etaj} gives $\eta_\rho^{(\nu)}(k_2)$.
With the block matrices in \eqref{eq:mixedF}-\eqref{eq:mixedGnotation}, the determinants
\eqref{eq:tau}-\eqref{eq:gS} take the form
\begin{subequations}
\label{eq:mixed12det}
    \begin{align}
    &\tau_{\nu}=1+\frac{c_1\rho^{(\nu)}_1}{2k_1}
        +\frac{\rho^{(\nu)}_2}{2k_2}
        \left(c_2+c_3\eta_\rho^{(\nu)}(k_2)-\frac{c_3}{k_2}\right)
        \left(1+\frac{\mathcal A_{12}c_1\rho^{(\nu)}_1}{2k_1}\right) \nn \\
    &\qquad +\frac{c_1c_3\rho^{(\nu)}_1\rho^{(\nu)}_2(k_2-k_1)}{k_2(k_1+k_2)^3}
        -\left(\frac{c_3\rho^{(\nu)}_2}{4k_2^2}\right)^2
        \left(1+\frac{\mathcal A_{12}^2c_1\rho^{(\nu)}_1}{2k_1}\right), \\
    &\sigma_{\nu}=\frac{\rho^{(\nu)}_2}{2k_2}
        \left(c_2+c_3\eta_\rho^{(\nu)}(k_2)-\frac{c_3}{k_2}\right)
        \left(d_2+(d_1+d_2)\frac{\mathcal A_{12}c_1\rho^{(\nu)}_1}{2k_1}\right)
        -\frac{c_3\rho^{(\nu)}_2(k_2^2+1)}{k_2(k_2^2-1)^2}
        \left(1+\frac{\mathcal A_{12}c_1\rho^{(\nu)}_1}{2k_1}\right) \nn \\
    &\qquad +\frac{c_1\rho^{(\nu)}_1}{k_1^2-1}
        +\frac{c_1c_3\rho^{(\nu)}_1\rho^{(\nu)}_2(k_2-k_1)(d_1+d_2)}{k_2(k_1+k_2)^3}
        -\left(\frac{c_3\rho^{(\nu)}_2}{4k_2^2}\right)^2
        \left(2d_2+(d_1+2d_2)\frac{\mathcal A_{12}^2c_1\rho^{(\nu)}_1}{2k_1}\right),\\
    &\theta_{\nu}(\xi)=1+\frac{c_1h_1(\xi)\rho^{(\nu)}_1}{2k_1}
        +\frac{\rho^{(\nu)}_2}{2k_2}
        \left(h_2(\xi)\left(c_2+c_3\eta_\rho^{(\nu)}(k_2)-\frac{c_3}{k_2}\right)
             -\frac{2c_3\xi}{(\xi+k_2)^2}\right)
        \left(1+\frac{h_1(\xi)\mathcal A_{12}c_1\rho^{(\nu)}_1}{2k_1}\right) \nn \\
    &\qquad\quad +\frac{c_1c_3 h_1(\xi)h_2(\xi)\rho^{(\nu)}_1\rho^{(\nu)}_2(k_2-k_1)}{k_2(k_1+k_2)^3}
        -\left(\frac{c_3h_2(\xi)\rho^{(\nu)}_2}{4k_2^2}\right)^2
        \left(1+\frac{h_1(\xi)\mathcal A_{12}^2c_1\rho^{(\nu)}_1}{2k_1}\right).
    \end{align}
\end{subequations}
Substitution of \eqref{eq:mixed12det} into \eqref{eq:detu23} gives the simplest mixed solution.
For $c_1=0$, the determinants reduce to \eqref{eq:tauJ}-\eqref{eq:gJ} with eigenvalue $k_2$
and constants $c_2,c_3$. For $c_3=0$, they reduce to the two-soliton expressions \eqref{eq:twowave}.

\subsubsection{Graphical illustrations}

For the plots of $u_1$ we subtract $apn+\beta m+c_0$ from $\epsilon_m u_1$.
We divide $u_2$ by its background solution, obtained from \eqref{eq:u3} with $\br=\boldsymbol{0}$. In this case $V(\xi)=1$ by \eqref{eq:V}.
The quantities shown in Figures~\ref{fig:soliton}--\ref{fig:mixed12} are thus
\begin{subequations}\label{eq:displaysolutions}
\begin{align}
& w_1=\epsilon_m u_1-apn-\beta m-c_0=(1-a^2)pS(1,-1),\\
& w_2=\frac{u_2}{(A+\epsilon_m B)\alpha^n+(C+\epsilon_m D)\alpha^{-n}}
     =\frac{(A+\epsilon_m B)\alpha^{2n}V(1)+(C+\epsilon_m D)V(-1)}
            {(A+\epsilon_m B)\alpha^{2n}+C+\epsilon_m D}.
\end{align}
\end{subequations}
The coefficients of $\alpha^n$ and $\alpha^{-n}$ in the background are $A+B$ and $C+D$ on even rows,
and $A-B$ and $C-D$ on odd rows. For the parameters given in the figure captions, the background is positive on $\mathbb Z^2$.
In each figure, the upper row shows $w_1$ and the lower row shows $w_2$.

The plane wave factors in \eqref{eq:notationwaves} and the coefficients $A+\epsilon_m B$ and $C+\epsilon_m D$ depend on $m$ only through $\epsilon_m=(-1)^m$.
Differentiation of the plane wave factors with respect to $k$ preserves this dependence. Hence, wherever the solutions are defined,
\begin{align}
\label{eq:plotperiod}
\wh{\wh{w}}_j=w_j,\quad j=1,2.
\end{align}
In Figures \ref{fig:soliton}(c), \ref{fig:two-soliton}(c), \ref{fig:Jordan}(c) and \ref{fig:mixed12}(c), $w_2$ is positive on both even and odd rows.
For $u_2$ we likewise have $\wh{\wh u}_2=u_2$, while $\wh{\wh u}_1-u_1=2\beta\epsilon_m$ by \eqref{eq:h2period}.
Related alternation occurs in the H1 solution in Figure~4(b) of \cite{ZYS2024} and the $\mathrm{H1}^{\mathrm a}$ solution in Figure 2(a) of \cite{WZS2024}.

\clearpage
\begingroup
\captionsetup[figure]{width=\linewidth,font={small,color=black},labelfont={color=black},skip=4pt}
\hypersetup{linkcolor=black}

\begin{figure}[p]
    \centering
    \includegraphics[width=.88\linewidth]{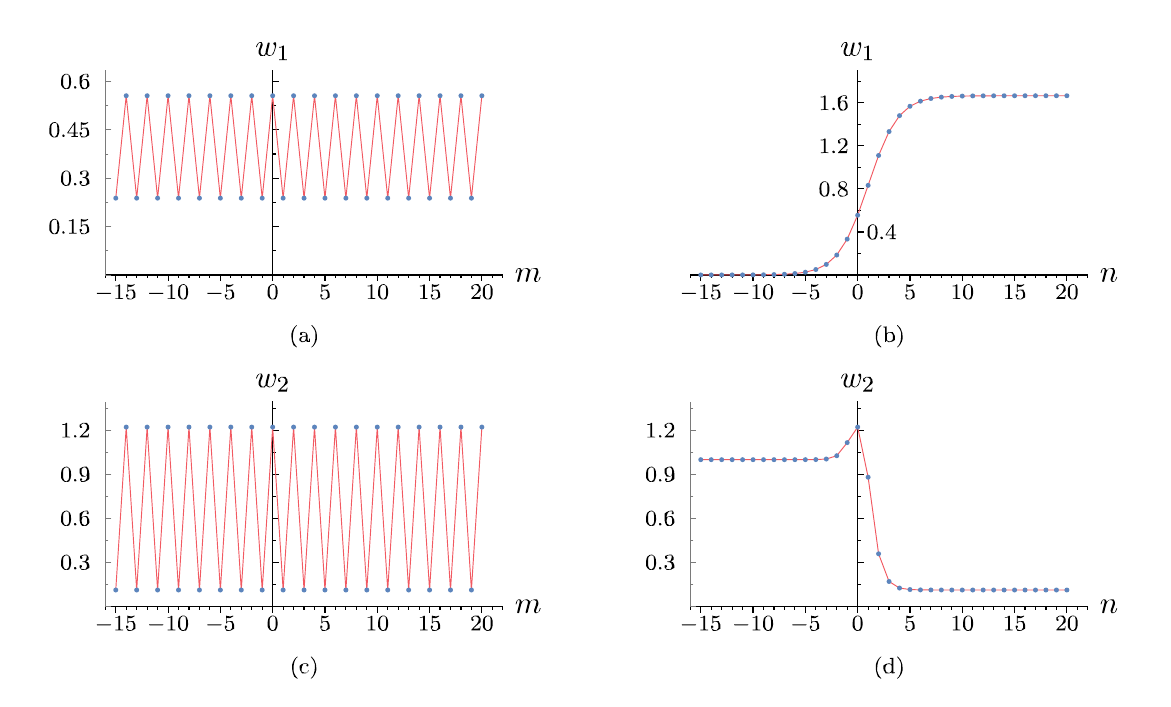}
    \caption{One-soliton solutions \eqref{eq:onesolution2} and \eqref{eq:onesolution3}
        at $n=0$ in \mbox{Figures}~\ref*{fig:soliton}(a) and~\ref*{fig:soliton}(c)
        and at $m=0$ in \mbox{Figures}~\ref*{fig:soliton}(b) and~\ref*{fig:soliton}(d).
        For $\mathrm{H2}^{\mathrm a}$, $a=3/2$, $p=1$, $k_1=1/2$ and $c_1=1/2$.
        For $\mathrm{H3}^{\mathrm m}_{\delta}$, $\alpha=2$, $A=7/8$, $B=5/8$,
        $C=3/8$, $D=1/8$, $k_1=4/5$ and $c_1=8/25$.
        Here $\rho_{1,0}^{(\nu)}=1$ for $\nu=1,2$.}
    \label{fig:soliton}
\end{figure}

\begin{figure}[p]
    \centering
    \includegraphics[width=.88\linewidth]{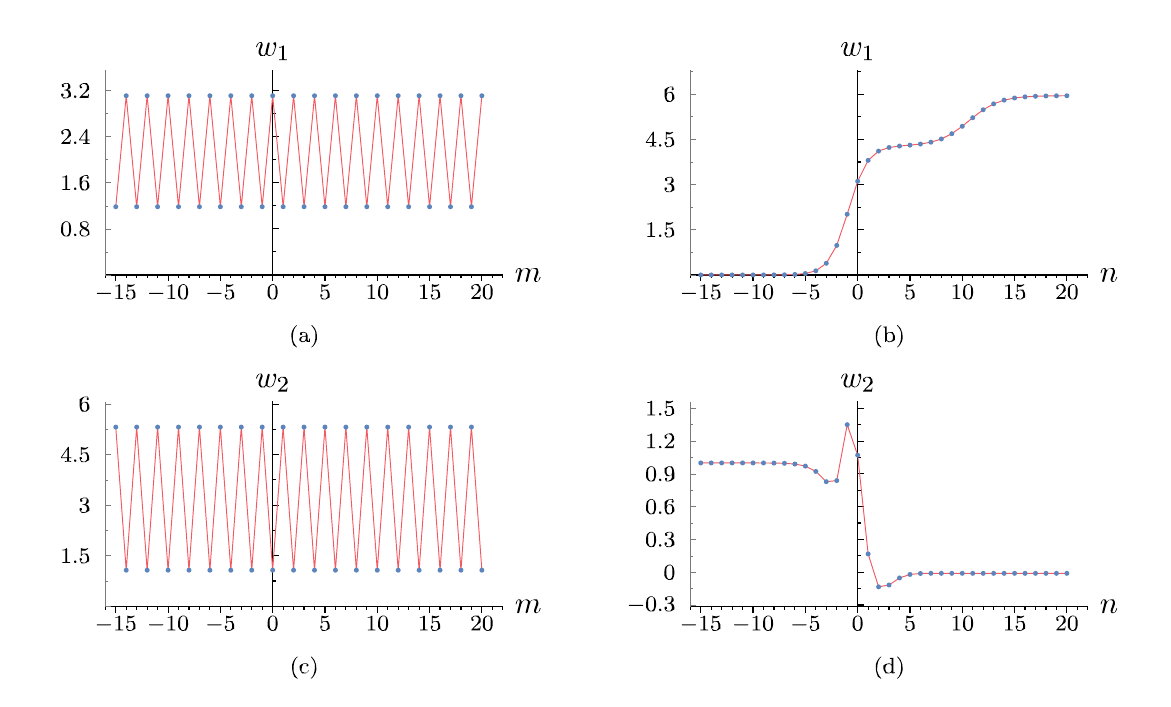}
    \caption{Two-soliton solutions \eqref{eq:twosolution1} and \eqref{eq:twosolution2}
        at $n=0$ in \mbox{Figures}~\ref*{fig:two-soliton}(a) and~\ref*{fig:two-soliton}(c)
        and at $m=0$ in \mbox{Figures}~\ref*{fig:two-soliton}(b) and~\ref*{fig:two-soliton}(d).
        For $\mathrm{H2}^{\mathrm a}$, $a=3/2$, $p=1$, $k_1=1/2$, $k_2=3/4$,
        $c_1=1/64$ and $c_2=4$.
        For $\mathrm{H3}^{\mathrm m}_{\delta}$, $\alpha=2$, $A=7/8$, $B=5/8$,
        $C=3/8$, $D=1/8$, $k_1=4/5$, $k_2=6/5$,
        $c_1=13/2$ and $c_2=3/2$.
        Here $\rho_{1,0}^{(\nu)}=\rho_{2,0}^{(\nu)}=1$ for $\nu=1,2$.}
    \label{fig:two-soliton}
\end{figure}

\clearpage

\begin{figure}[p]
    \centering
    \includegraphics[width=.88\linewidth]{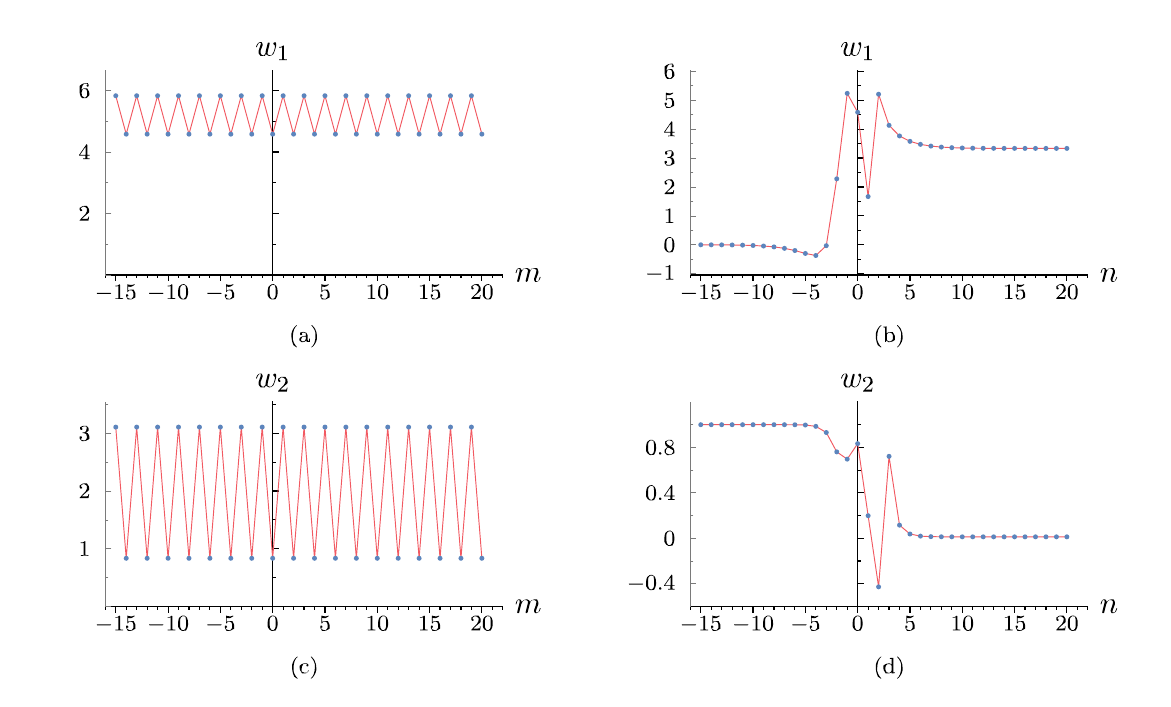}
    \caption{Second-order Jordan-block solutions given by
        \eqref{eq:detu23} and \eqref{eq:tausithJ}
        at $n=0$ in \mbox{Figures}~\ref*{fig:Jordan}(a) and~\ref*{fig:Jordan}(c)
        and at $m=0$ in \mbox{Figures}~\ref*{fig:Jordan}(b) and~\ref*{fig:Jordan}(d).
        For $\mathrm{H2}^{\mathrm a}$, $a=3/2$, $p=1$, $k_1=1/2$, $c_1=21/4$ and $c_2=3/2$.
        For $\mathrm{H3}^{\mathrm m}_{\delta}$, $\alpha=2$, $A=7/8$, $B=5/8$,
        $C=3/8$, $D=1/8$, $k_1=4/5$, $c_1=4$ and $c_2=-1/2$.
        Here $\rho_{1,0}^{(\nu)}=1$ for $\nu=1,2$.}
    \label{fig:Jordan}
\end{figure}

\begin{figure}[p]
    \centering
    \includegraphics[width=.88\linewidth]{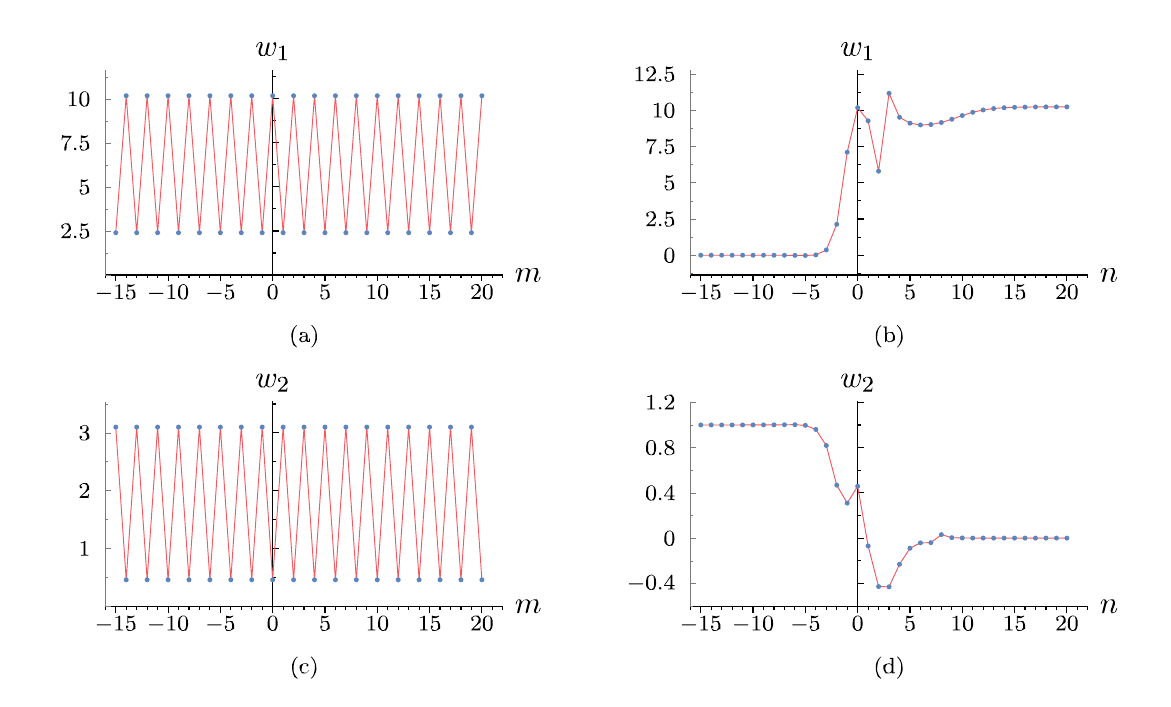}
    \caption{Diagonal-Jordan-block mixed solutions given by
        \eqref{eq:detu23} and \eqref{eq:mixed12det}
        at $n=0$ in \mbox{Figures}~\ref*{fig:mixed12}(a) and~\ref*{fig:mixed12}(c)
        and at $m=0$ in \mbox{Figures}~\ref*{fig:mixed12}(b) and~\ref*{fig:mixed12}(d).
        For $\mathrm{H2}^{\mathrm a}$, $a=3/2$, $p=1$, $k_1=1/2$, $k_2=3/4$,
        $c_1=1$, $c_2=5$ and $c_3=2$.
        For $\mathrm{H3}^{\mathrm m}_{\delta}$, $\alpha=2$, $A=7/8$, $B=5/8$,
        $C=3/8$, $D=1/8$, $k_1=4/5$, $k_2=6/5$,
        $c_1=4$, $c_2=1/2$ and $c_3=-1/2$.
        Here $\rho_{1,0}^{(\nu)}=\rho_{2,0}^{(\nu)}=1$ for $\nu=1,2$.}
    \label{fig:mixed12}
\end{figure}

\clearpage
\endgroup

\section{Conclusions}
\label{sec:Conclusions}

In this paper, we have developed the Cauchy matrix approach for the H2$^\mathrm{a}$ and H3$^\mathrm{m}_{\delta}$ equations. 
Compared with the Cauchy matrix treatment of the ABS equations \cite{NAH2009}, the present constructions retain the same algebraic ingredients: 
a rank-one Sylvester equation, the scalar functions $S(\xi,\eta)$ and $V(\xi)$, and their symmetry properties and shift identities. 
The main difference lies in the dispersion relations and the way the elementary matrix shifts represent lattice translations. 
In the standard ABS setting, the two lattice directions are associated with constant lattice parameters. Here, the H2$^\mathrm{a}$
construction involves an alternating parameter in the $m$-direction, whereas the H3$^\mathrm{m}_{\delta}$ construction has a sign-reversing $m$-shift, 
with another elementary matrix shift representing the combined $(n,m)$-shift. Thus, the torqued equations are accommodated within the same Sylvester-equation 
framework by modifying its lattice realization.

For H2$^\mathrm{a}$, the plane wave factor determines the dispersion relations, and the resulting shift identities for $S(\xi,\eta)$ yield a semi-autonomous NQC equation. 
The specialization $(\xi,\eta)=(1,-1)$, followed by a point transformation, then recovers H2$^\mathrm{a}$. For H3$^\mathrm{m}_{\delta}$, the plane wave factor derived from the auto-BT
for $\delta=0$ specifies a different DES. The corresponding identities for $V(1)$ and $V(-1)$ first recover H3$^\mathrm{m}_{0}$ through the 
expressions $\alpha^n V(1)$ and $\alpha^{-n}V(-1)$. Their combination with parity-dependent coefficients incorporates the term proportional to $\delta$, under
the constraint \eqref{eq:constraint}. These constructions preserve the role of the scalar functions in the ABS Cauchy matrix approach, 
while introducing alternating lattice dependence into the dispersion relations and dependent-variable transformations.

Explicit solutions were obtained by solving the DESs for diagonal, Jordan-block and mixed canonical forms of the spectral matrix. 
As in the Cauchy matrix approach to the ABS equations \cite{ZZ2013}, these choices yield multisoliton solutions, Jordan-block solutions and soliton-Jordan-block 
mixed solutions, respectively. The determinant representations of $S(1,-1)$ and $V(\pm1)$ provide explicit solution formulas for both torqued equations. 
We also presented low-order solutions and graphical illustrations to examine their dependence on the lattice variables.

A distinctive feature of the constructed solutions is their parity dependence in the $m$-direction. Unlike the generic plane wave factors in the autonomous 
ABS construction, which carry independent exponential dependence on both lattice variables, the plane wave factors used here depend on $m$ only through its
parity. Consequently, wherever they are defined, the H3$^\mathrm{m}_{\delta}$ solutions are two-periodic in $m$, while the H2$^\mathrm{a}$ solutions 
satisfy $\wh{\wh{u}}-u=2\beta\epsilon_m$ and become two-periodic after subtraction of their background. Spectral differentiation preserves 
this property, so it also holds for the Jordan-block and mixed solutions. Together with the earlier treatment of H1$^\mathrm{a}$ \cite{WZS2024}, these results extend the
Cauchy matrix framework to the remaining torqued H-type equations and clarify both its algebraic continuity with the ABS construction and the distinct 
lattice dependence introduced by torquing.

Several questions remain open for further investigation. First, it would be useful to identify how the solution families constructed here are embedded 
in the general solutions obtained through Darboux integrability. Such a comparison could clarify the role of the spectral parameters and the restrictions 
imposed by the present determining equation sets \cite{GSY2018}. Second, the two-periodic dependence on $m$ originates from the chosen dispersion relations. Whether these 
relations can be generalized within a Sylvester-equation framework to describe a broader class of lattice dependence deserves further study. Finally, 
the determinant representations suggest investigating bilinear formulations of H2$^{a}$ and H3$^{m}_{\delta}$ 
and their relation to the corresponding ABS constructions. This may provide a more direct understanding of how torquing acts on the associated $\tau$ functions.

\vskip 20pt
\section*{Data availability}
Data sharing is not applicable to this article, as no datasets were generated or analysed during the current study.

\vskip 20pt
\section*{Conflict of interest statement}
The authors declare that they have no conflict of interest.

\vskip 20pt
\section*{Acknowledgments}
This project is supported by the National Natural Science Foundation of China (Grant No.\ 12071432) and the Natural
Science Foundation of Zhejiang Province (Grant No.\ LZ24A010007).

\appendix
\section{The ABS list}
\label{app:abs}

The ABS equations are (cf. \cite{ABS2003})
\begin{subequations}
\begin{align*}
    \mathrm{H1}:\quad & (u-\wh{\wt{u}})(\wt{u}-\wh{u})-p+q=0, \\
    \mathrm{H2}:\quad & (u-\wh{\wt{u}})(\wt{u}-\wh{u})-(p-q)(u+\wt{u}+\wh{u}+\wh{\wt{u}}+p+q)=0, \\
    \mathrm{H3}_{\delta}:\quad & p(u\wt{u}+\wh{u}\wh{\wt{u}})-q(u\wh{u}+\wt{u}\wh{\wt{u}})+\delta(p^2-q^2)=0, \\
    \mathrm{A1}_{\delta}:\quad & p(u+\wh{u})(\wt{u}+\wh{\wt{u}})-q(u+\wt{u})(\wh{u}+\wh{\wt{u}})-\delta^2pq(p-q)=0, \\
    \mathrm{A2}:\quad & p(1-q^2)(u\wt{u}+\wh{u}\wh{\wt{u}})-q(1-p^2)(u\wh{u}+\wt{u}\wh{\wt{u}})
    -(p^2-q^2)(1+u\wt{u}\wh{u}\wh{\wt{u}})=0, \\
    \mathrm{Q1}_{\delta}:\quad & p(u-\wh{u})(\wt{u}-\wh{\wt{u}})-q(u-\wt{u})(\wh{u}-\wh{\wt{u}})+\delta^2pq(p-q)=0, \\
    \mathrm{Q2}:\quad & p(u-\wh{u})(\wt{u}-\wh{\wt{u}})-q(u-\wt{u})(\wh{u}-\wh{\wt{u}})
    +pq(p-q)(u+\wt{u}+\wh{u}+\wh{\wt{u}}-p^2+pq-q^2)=0, \\
    \mathrm{Q3}_{\delta}:\quad & p(1-q^2)(u\wh{u}+\wt{u}\wh{\wt{u}})-q(1-p^2)(u\wt{u}+\wh{u}\wh{\wt{u}})
    -(p^2-q^2)\left(\wt{u}\wh{u}+u\wh{\wt{u}}+\frac{\delta^2(1-p^2)(1-q^2)}{4pq}\right)=0, \\
    \mathrm{Q4}:\quad & \mathopen{}\operatorname{sn}(p)(u\wt{u}+\wh{u}\wh{\wt{u}})-\operatorname{sn}(q)(u\wh{u}+
    \wt{u}\wh{\wt{u}})
    +\operatorname{sn}(p-q)\bigl(k\operatorname{sn}(p)\operatorname{sn}(q)(u\wt{u}\wh{u}\wh{\wt{u}}+
    1)-\wt{u}\wh{u}-u\wh{\wt{u}}\bigr)=0.
\end{align*}
\end{subequations}
Here Q4 is written in the Hietarinta form \cite{H2005}; $k$ is the elliptic modulus of the Jacobi sine function
$\operatorname{sn}$.

\section{The torqued ABS list}
\label{app:torqued}

The torqued ABS equations are (cf. \cite{ZZK2021})
\begin{flalign*}
    \mathrm{H1}^{\mathrm{a}}:\quad & (u-\wt{u})(\wh{\wt{u}}-\wh{u})-p=0, &  & \\
    \mathrm{H2}^{\mathrm{a}}:\quad & (u-\wt{u})(\wh{\wt{u}}-\wh{u})-p(u+\wt{u}+\wh{u}+\wh{\wt{u}}+p+2q)=0, &  & \\
    \mathrm{H3}^{\mathrm{m}}_{\delta}:\quad & p(u\wh{\wt{u}}+\wt{u}\wh{u})-(u\wh{u}+\wt{u}\wh{\wt{u}})+\delta(p^2-1)q=0, &
    & \\
    \mathrm{A1}^{\mathrm{a}}_{\delta}:\quad & (p+q)(u+\wh{u})(\wt{u}+\wh{\wt{u}})-q(u+\wh{\wt{u}})(\wh{u}+\wt{u})
    -\delta^2pq(p+q)=0, &  & \\
    \mathrm{A2}^{\mathrm{m}}:\quad & p(1-q^2)(u\wh{\wt{u}}+\wt{u}\wh{u})-(1-p^2q^2)(u\wh{u}+\wt{u}\wh{\wt{u}})-(p^2-1)q(1+
    u\wt{u}\wh{u}\wh{\wt{u}})=0, &  & \\
    \mathrm{Q1}^{\mathrm{a}}_{\delta}:\quad & (p+q)(u-\wh{u})(\wh{\wt{u}}-\wt{u})-q(u-\wh{\wt{u}})(\wh{u}-\wt{u})
    +\delta^2pq(p+q)=0, &  & \\
    \mathrm{Q2}^{\mathrm{a}}:\quad & (p+q)(u-\wh{u})(\wh{\wt{u}}-\wt{u})-q(u-\wh{\wt{u}})(\wh{u}-\wt{u})+pq(p+q)(u+\wt{u}+
    \wh{u}+\wh{\wt{u}}-p^2-pq-q^2)=0, &  & \\
    \mathrm{Q3}^{\mathrm{m}}_{\delta}:\quad & p(1-q^2)(u\wh{u}+\wt{u}\wh{\wt{u}})-(1-p^2q^2)(u\wh{\wt{u}}+\wt{u}\wh{u})
    -(p^2-1)q\left(u\wt{u}+\wh{u}\wh{\wt{u}}+\frac{\delta^2(1-p^2q^2)(1-q^2)}{4pq^2}\right)=0, &  & \\
    \mathrm{Q4}^{\mathrm{a}}:\quad & \mathopen{}\operatorname{sn}(p+q)(u\wh{\wt{u}}+
    \wt{u}\wh{u})-\operatorname{sn}(q)(u\wh{u}+\wt{u}\wh{\wt{u}})+\operatorname{sn}(p)\bigl(k\operatorname{sn}(p+
    q)\operatorname{sn}(q)(u\wt{u}\wh{u}\wh{\wt{u}}+1)
    -\wh{u}\wh{\wt{u}}-u\wt{u}\bigr)=0. &  &
\end{flalign*}
For $\mathrm{H3}^{\mathrm{m}}_{\delta}$, the appendix parameters $p$ and $q$ are written as ${\mathring{p}}$ and
${\mathring{q}}$ in \eqref{eq:h3}.

\end{document}